\documentclass[%
preprint,
 amsmath,amssymb,
 aps,
]{revtex4-2}

\usepackage{graphicx}
\usepackage{dcolumn}
\usepackage{bm}

\usepackage{siunitx}

\usepackage{comment}
\usepackage{array}
\usepackage{subcaption}
\usepackage{physics}
\usepackage{multirow}%
\usepackage{tabularx}
\usepackage{amsmath,amssymb,amsfonts}%
\usepackage{amsthm}%
\usepackage{mathrsfs}%
\usepackage[title]{appendix}%
\usepackage{xcolor}%
\usepackage{svg}

\usepackage{tikz}
\usetikzlibrary{positioning}
\usepackage{mwe}

\usepackage{textcomp}%
\usepackage{booktabs}%
\usepackage{algorithm}%
\usepackage{algorithmicx}%
\usepackage{algpseudocode}%
\usepackage{listings}%

\begin{document}

\preprint{APS/123-QED}

\title{Scalable Functional Design of 3D Engineered Tissues Using Minimal Supply Networks}%

\author{Pramodt Srinivasula}
 \email{pramodt.research@gmail.com}
\affiliation{ElectroSoft Labs LLP, Mumbai, India}%


\begin{abstract}
Fabricated vascular-like supply networks are essential for developing scalable engineered tissue models for biomedical and pharmaceutical applications. 
While, replicating multiscale hierarchical biological vasculature with advanced biofabrication techniques has been a recent trend in tissue model engineering, an efficient bioengineered design with simpler geometries for reliable, and easily fabricated larger tissue models is still lacking. 
This work identifies that the architecture of the \textit{in vivo} vascular network, arising from complex developmental biological system, is fundamentally correlated to tissue-specific cellular metabolic requirements. This relationship is quantified through a nearly constant cellular metabolic oxygen demand--vascular supply ratio, $\gamma$, observed across tissues spanning a wide range of metabolic demands. Building on this principle, a novel metabolism-centered bioreactor supply network design methodology is developed using a coupled metabolic species transport model. 
Species advection, diffusion, and nonlinear metabolic reactions within the supply network, channel walls, and surrounding cellular matrix are incorporated into a tissue independent nondimensional framework and solved to analyze transport behavior in a minimal Cartesian-grid vascular architecture. 
Three tissue-independent design laws are derived to govern hypoxia onset, metabolic cell population distribution, and flow redundancy for operational reliability. Based on these laws, three representative non-hierarchical network designs are derived to standardize the future fabrication methodologies, while achieving the \textit{in vivo}-like demand --supply ratio $\gamma$, required for centimeter length scale tissue models. 
This comprehensive framework therefore represents a paradigm shift in the bioengineering design of scalable engineered tissue systems by emulating the meta- bolic support function of vascular networks, rather than replicating the geometric morphology of native vasculature.

\textbf{Keywords:} \emph{Bioengineered tissue model, Bioprinted microvascular networks, Bioreactor design, Microfluidic network,  Michaelis-Menten kinetics, Reaction--diffusion transport, Scalable bioprocess}
\end{abstract}

\maketitle

\newpage
\begin{center}
    \includegraphics[width=1.\linewidth]{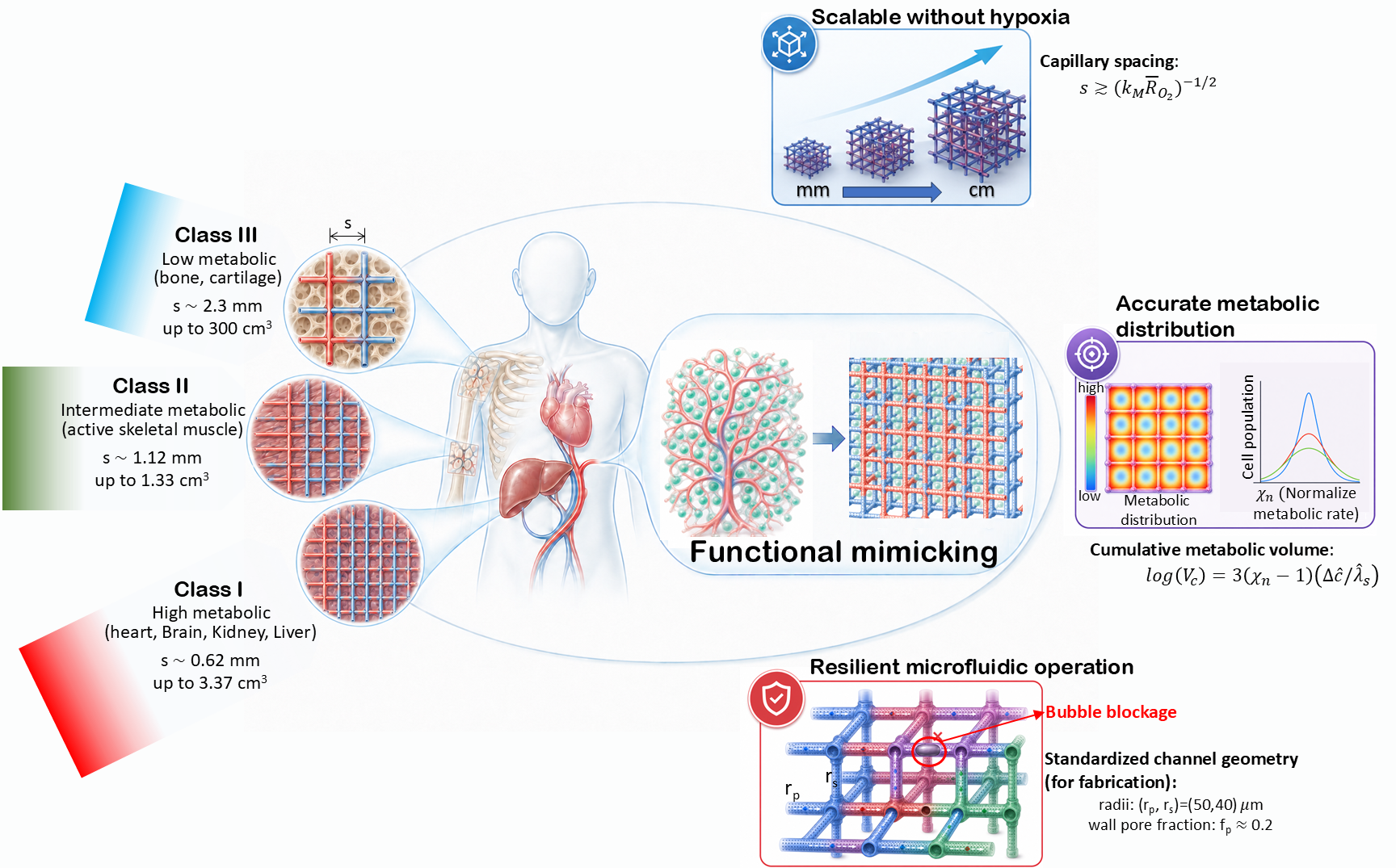}
    \small Graphical Abstract Illustration
\end{center}

\section{Introduction}\label{sec:Intro}
Large three-dimensional (3D) engineered tissue models are increasingly required for biomedical research, pharmaceutical testing, and regenerative medicine applications \cite{kretzschmar2016organoids,polini2014organs}. Although significant progress has been achieved in organoids, scaffold-based cultures, and organ-on-a-chip systems \cite{zhao2022organoids,jin2024advancing,marchini2022synthetic,kinstlinger2020generation}, the scalable realization of metabolically active tissue constructs remains a major challenge \cite{gornicki2024biomimetic,wang2024two}. Existing culture approaches are often restricted to dimensions of a few hundred micrometers due to limitations in oxygen and nutrient transport, resulting in spatially nonuniform metabolic activity and the onset of hypoxic regions within the tissue \cite{grimes2014method,place2017limitations,berger2018millifluidic}. Consequently, the development of scalable tissue models increasingly requires engineered supply systems capable of maintaining controlled transport of metabolic species throughout the construct.

Recent advances in biofabrication and additive manufacturing have enabled the fabrication of artificial vascular-like channel networks integrated within hydrogel and scaffold-based tissue constructs \cite{sarker20183d,kinstlinger2020generation,grebenyuk2019engineering,zheng2024recent}. These fabricated synthetic supply networks offer several advantages over grown biological vasculature for \textit{in vitro} tissue systems  \cite{zhang2021vascularized,lee2023machine}, including controllable geometry, rapid integration during tissue growth, operational simplicity using aqueous culture media, and compatibility with scalable manufacturing processes. Accordingly, substantial efforts have focused on developing increasingly sophisticated fabrication techniques and geometrically complex multiscale vascular architectures \cite{margolis2023manufacturing,o2022engineering}.

Multiple biofabrication and 3D microfabrication techniques have been developed to create perfusable vascular-like channel architectures embedded within cell-laden hydrogels and extracellular-matrix-derived materials, including extrusion-, laser-, stereolithography-, casting-, sacrificial-pattern-, and bioink-based fabrication approaches \cite{miller2012rapid,raimondi2012two,rayner2021multiphoton,grebenyuk2023large,skylar2019biomanufacturing,kinstlinger2020generation,shiwarski2021emergence,chae2023bioprinting,zhang2021recent,hann2019recent,sarker20183d}.
These approaches have demonstrated thick pre-vascularized tissue constructs with prolonged perfusion, endothelialization, and improved tissue-specific functionality under active flow conditions \cite{you2023high,yeo2024synergistic}. Hybrid fabrication strategies combining electrospun macro-scale scaffolds with bioprinted meso- and microvascular networks have further enabled hierarchical perfusable systems supporting high cell viability and physiologically relevant endothelial phenotypes in millimeter-scale tissues \cite{son2026triple}. Integration with organ-on-a-chip and microphysiological platforms has additionally enabled actively perfused tissue models with sustained metabolic and secretory functionality \cite{shiwarski20253d,byrne2024adaptable,fritschen2024high}. 

Despite these advances, establishing generalized and scalable engineering design principles for such fabricated supply networks based on cellular metabolic species transport requirements \cite{rouwkema2009supply} remains an important unresolved challenge. In engineered tissue systems, the transport of oxygen, nutrients, and metabolic waste products through the coupled supply network, channel walls, and surrounding cellular matrix fundamentally governs tissue viability, metabolic activity, and achievable construct dimensions \cite{bonart2025computational}. Consequently, the functional performance of a tissue model depends not only on fabrication sophistication or geometric complexity, but also on the ability of the fabricated network to sustain the required metabolic transport conditions throughout the construct. Furthermore, unlike natural vascular systems involving blood rheology, biochemical regulation, and adaptive vascular remodeling \cite{zhang2021vascularized,lee2023machine}, fabricated aqueous microfluidic networks operate under substantially different transport and operational constraints. Therefore, direct replication of \textit{in vivo} vascular morphology does not necessarily result in optimal or scalable designs for engineered tissue systems, motivating the need for generalized transport-constrained and fabrication-aware design methodologies for fabricated tissue supply networks.

In our previous work, a coupled transport framework incorporating advective--diffusive species transport, transfer through channel walls, and nonlinear cellular metabolic consumption was developed for different tissue segment geometries, with particular emphasis on Cartesian-grid supply network configurations \cite{bonart2025computational}. The analysis identified the governing parametric dependencies controlling metabolic species distribution and tissue viability, including the influence of supply oxygen concentration.

Building upon this foundation, the present work introduces a dimensionless modeling framework to derive tissue-independent design laws for engineered tissue systems. The analysis establishes scaling laws governing hypoxia onset, metabolic population distribution, and flow redundancy within non-hierarchical Cartesian supply networks. The overall objective is to formulate holistic design principles that integrate cellular metabolic requirements with fabrication feasibility and reliable network operation. Based on these principles, the scalability limits and performance characteristics of Cartesian supply networks are quantified, leading to three representative tissue-specific network designs that facilitate standardized fabrication through combined geometric and operational design criteria.

\section{Motivation: Metabolic correlated vascular structure}

\begin{figure*}[h]
    \centering
    \includegraphics[width=1\linewidth]{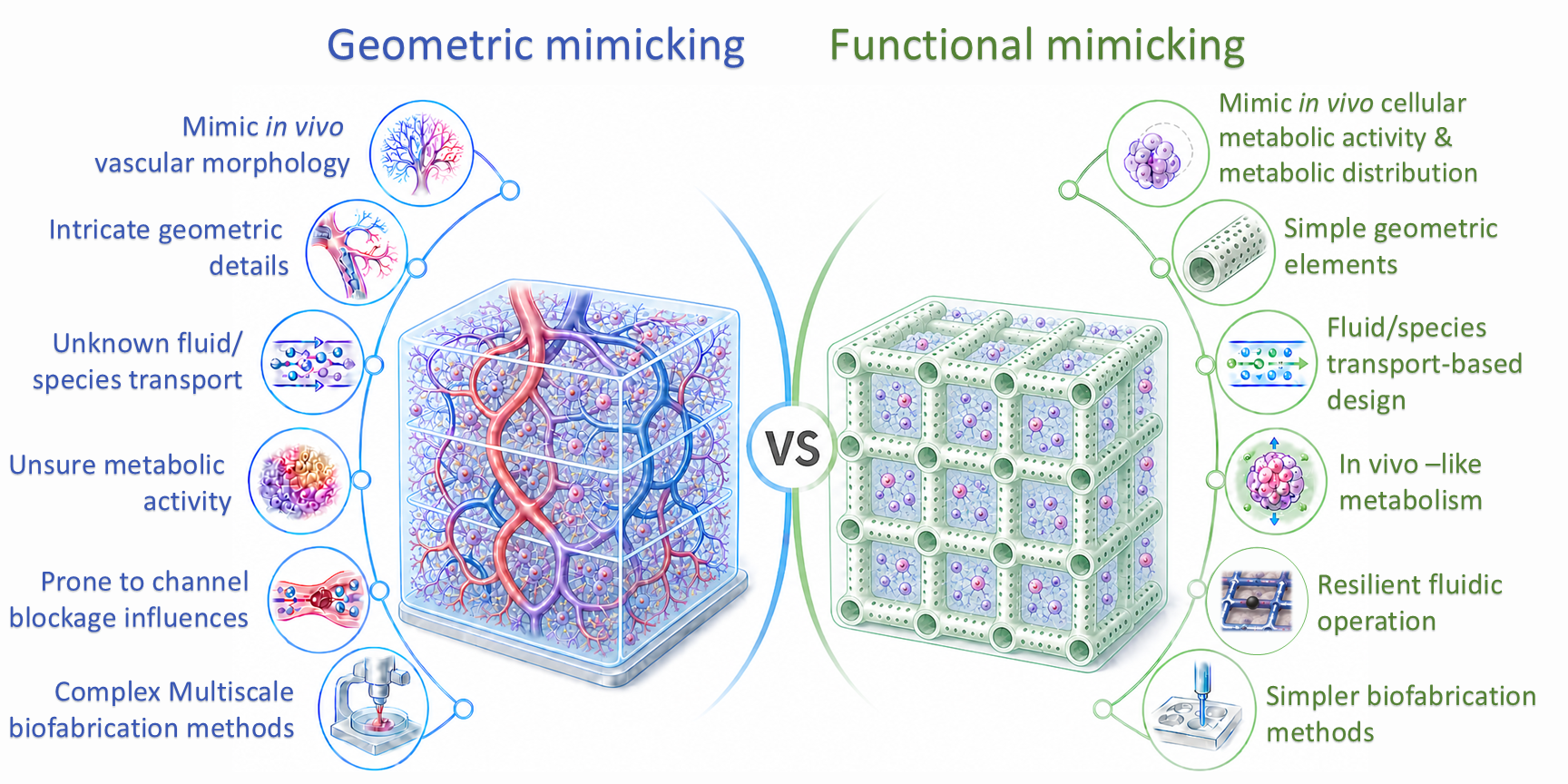}
    \caption{Comparison of the two design approaches, geometric and functional mimicking (based on cartesian grid network \citep{metzger1976influence,miller2012rapid,bonart2025computational}), for fabricated supply networks in tissue models. (color online)}
    \label{fig:FunctionalDesignScheme}
\end{figure*}

Engineered tissue systems may be interpreted as metabolically active bioreactors in which the functionality and scalability of the construct depend on maintaining adequate transport of oxygen, nutrients, and removing the metabolic waste products throughout the cellular matrix. From a transport engineering perspective, the artificial supply network and the surrounding tissue matrix together constitute a coupled advection--diffusion--reaction system whose performance governs tissue viability, operational stability, and achievable construct dimensions. In native tissues, vascular structures evolve dynamically during tissue development through complex biological processes involving angiogenesis, morphogenesis, immune interactions, and regulatory feedback mechanisms. As a result, the vascular architecture adapts closely to local transport requirements, with capillary density and spacing correlating strongly with cellular density and metabolic activity \cite{teutsch2005modular}. Hence motivation shall be drawn not from the structure but the functionality of the \textit{in vivo} vascular network. 

Figure~\ref{fig:FunctionalDesignScheme} illustrates the fundamental distinction between two contrasting design philosophies for vascularized engineered tissue systems. Current biofabrication approaches are predominantly focused on the geometric mimicking of \textit{in vivo} vasculature through the fabrication of intricate multiscale hierarchical vascular networks that resemble physiological architectures. However they use qualitatively different supply medium (aqueous solvents) and construction materials (often rigid walled 3D printed channels). Hence, while such approaches achieve structural biomimicry, the underlying transport physics governing fluid flow, species delivery, and cellular metabolic activity often remain insufficiently characterized and complicated, particularly as tissue dimensions increase. Consequently, uncertainties arise in maintaining physiologically relevant metabolic activity and metabolic population distributions throughout the cellular construct, while the geometrical complexity further increases susceptibility to flow instabilities and the fluidic channels blockage-induced operational failures. Moreover, the fabrication of such highly intricate vascular architectures typically necessitates sophisticated biofabrication methodologies with substantial manufacturing complexity. 

In contrast, the present work adopts a functional mimicking strategy centered on reproducing the target \textit{in vivo}-like cellular metabolic activity and its spatial distribution rather than directly replicating vascular geometry. In this framework, the vascular network architecture is derived from the coupled transport behavior of advection, diffusion, and nonlinear cellular metabolism, enabling the use of geometrically simple and fabrication-convenient Cartesian supply networks. The resulting transport-driven design methodology allows systematic prediction of supply spacing, metabolic cell population distribution, and operational reliability while maintaining physiologically relevant tissue functionality. Importantly, the incorporation of secondary transverse flow pathways provides enhanced robustness against localized channel blockage, thereby improving long-duration fluidic reliability. Collectively, this paradigm shifts the emphasis of tissue model engineering from geometric biomimicry toward functionally predictive, scalable, and fabrication-accessible metabolic design. 

To motivate this design philosophy, representative vascular and metabolic parameters of different human tissues reported in the literature are summarized in Table~\ref{tab:dataFromLiter}. The compiled data include vascular geometric characteristics, cellular densities, oxygen consumption kinetics, and derived transport length scales obtained or estimated from the scarce literature primarily to represent \textit{in vivo} measurements as elaborated in the \emph{Supplementary Information}.

\begin{table*}[t]\centering
\caption[Tissue data from literature]{Estimated characteristic transport length scales for major human tissues based on representative vascular architecture and cellular metabolic activity data.} \label{tab:dataFromLiter}

\scriptsize
\begin{tabular}{|c|c|c|c|}\toprule
\multicolumn{1}{|c|}{\multirow{3}{*}{}} 
& \multicolumn{3}{|c|}{\multirow{1}{*}{Tissue vascular structure}} \\
Parameter & high capillary density & medium capillary density & low capillary density \\
\hline
Type of relevant tissues (similar to \citet{bonart2025computational})& heart, brain, kidney, liver& active skeletal muscle & fat, bone, cartilage\\
\hline
Mean diameter of capillaries [$\mu$m]& $5$ $^[$ \cite{murphy2023vitro}$^]$ & $7.5$ $^[$ \cite{murphy2023vitro}$^]$ & $7.5$ $^[$ \cite{murphy2023vitro}$^]$ \\
\hline
Vascular density [mm$^{-3}$] & $2500$-$3000$ $^[$ \cite{murphy2023vitro}$^]$ & $500$-$1500$  $^[$ \cite{murphy2023vitro,zeller2017investigation}$^]$ & $<100$ $^[$ \cite{murphy2023vitro}$^]$  \\
\hline 
Mean inter-vascular separation [$\mu$m] $^{[1]}$& $13.4$-$15$& $21$-$39$&  $>87$\\
\hline 
Vascular supply length scale ($\lambda_s$) [mm] $^{[2]}$ 
& $1.35\pm0.5$& $2.5\pm0.7$& $\lesssim7.1$\\
\hline
Tissue cell density ($\rho_{T}$) [cells/m$^3$]& $\sim (2.5 \pm 0.75) \times 10^{14}$ $^[$\cite{vinnakota2004myocardial, springer2023metabolic, chung2022metabolic, wang2022analyzing, dash2008modeling}$^]$& $\sim 3 \times 10^{13}$ $^[$\cite{li2012computational}$^]$& $1.4 \times 10^{13}$ $^[$ \cite{zhou2004factors}$^]$ \\
\hline
Maximum oxygen consumption rate ($k_{OCR}$)[mol/s/cell]& $\sim 1 \times 10^{-17}$ $^[$ \cite{magliaro2019oxygen}$^]$& $\sim 1 \times 10^{-16}$ $^[$ \cite{pilotto2022near, hatton2023human}$^]$& $\sim 3 \times 10^{-18}$ $^[$ \cite{zhou2004factors}$^]$\\
\hline
Michaelis-Menten constant for oxygen consumption by cells ($k_m$) [mM] & $5 \times 10^{-3}$ $^[$ \cite{magliaro2019oxygen}$^]$  & $(2.75 \pm 1.5) \times 10^{-2}$ $^[$\cite{boska1994atp,barstow1994changes,zuccarelli2021peripheral}$^]$& $8.4 \times 10^{-4}$ $^[$ \cite{zeller2017investigation,wust2009fiber}$^]$ , $10^{-2}$ $^[$ \cite{moaty2010innovative,zhou2004factors}$^]$ \\
\hline 
Oxygen consumption length scale ($\lambda_c$) [mm] $^{[3]}$ 
&$0.037$& $0.08$& $0.18$\\
\hline 
Functional demand to structural supply ratio ($\gamma=\lambda_s/\lambda_c$) & $\approx 36$& $\approx 31$& $\approx 39 ^{[4]} $\\
\hline
\end{tabular}
$^{[1]}$ Calculated in line with Murphy et.al.\cite{murphy2023vitro}.\\
$^{[2]}$ Calculated from equation \ref{eq:supply_length}.\\
$^{[3]}$ Calculated from equation \ref{eq:consumption_length}. In all cases, the diffusivity of oxygen in the tissue matrix considered as nearly uniform, and is $7 \times 10^{-10}$m$^2$s$^{-1}$. \\
$^{[4]}$ with $k_M\approx 0.002$ mM
\end{table*}

To characterize the transport capability of a vascular network, a representative supply length scale, $\lambda_s$, is defined as the ratio of the tissue matrix volume ($\mathcal{V}$) to the total capillary surface area ($\mathcal{A}$),
\begin{align}\label{eq:supply_length}
\lambda_s=\mathcal{V}/\mathcal{A},
\end{align}
which represents a characteristic transport distance over which metabolic species must diffuse through the cellular matrix.
The mean inter-vascular separation values listed in Table~\ref{tab:dataFromLiter} were estimated from the vascular density data reported by \citet{murphy2023vitro} using a simplified geometric approximation of the capillary arrangement (refer \emph{Supplementary Information}). 
Based on the resulting values of $\lambda_s$, the tissues may be classified into three broad transport regimes corresponding to high, medium, and low capillary-density tissues. Highly metabolic tissues such as the heart, brain, kidney, and liver exhibit dense vascularization and small inter-capillary separation distances, whereas tissues such as fat, bone, and cartilage possess comparatively sparse vascular structures. Active skeletal muscle represents an intermediate transport regime between these two extremes.

The cellular metabolic activity is further characterized through a consumption length scale, $\lambda_c$, defined as
\begin{align}
\lambda_c=\sqrt{\frac{D_{O_2,T}k_M}{\rho_T k_{OCR}}},
\label{eq:consumption_length}
\end{align}
where $D_{O_2,T}$ is the oxygen diffusivity in the tissue matrix, $\rho_T$ is the tissue cell density, $k_{OCR}$ is the maximum oxygen consumption rate, and $k_M$ is the Michaelis--Menten constant. This length scale represents the effective diffusion--reaction transport distance associated with cellular oxygen consumption within the tissue matrix.  Refer \emph{Supplementary Information} for the complete mathematical model and for a detailed estimation of representative values of the parameters.
The data indicate that tissues with higher capillary density (smaller $\lambda_s$) generally also exhibit larger cellular densities and higher oxygen consumption capabilities, i.e., smaller $\lambda_c$. The dimensionless ratio of the supply length scale to the consumption length scale
\begin{align}
\gamma=\lambda_s/\lambda_c,
\label{eq:demand-supplyRatio}
\end{align}
representing the functional demand-to-structural supply relationship, remains of similar magnitude $\approx 30-40$ across tissues with substantially different vascular densities. This observation strongly suggests that vascular architecture is fundamentally governed by metabolic transport requirements, thereby providing the basis for systematically designing artificial tissue supply networks independent of biological vascular morphology. While the capillary diameter remains approximately unchanged across tissue classes, the capillary density vary significantly, indicating that tissue metabolic demand is primarily accommodated through changes in vascular spacing rather than vessel size in the human body.

In the light of the above observations, three essential design considerations are identified to systematically relate the supply network structure to the metabolic transport requirements of engineered tissues. First, the local metabolic state of a cell is governed primarily by the concentrations of metabolic species in its immediate microenvironment rather than by the external macroscopic arrangement of the supply network. Consequently, the transport design must ensure adequate local species availability through appropriate control of channel spacing, channel wall transfer, and species supply concentrations.

Second, any supply network architecture inherently produces spatially nonuniform species distributions and corresponding variations in cellular metabolic activity throughout the tissue construct. Therefore, the design objective should not necessarily be the geometric replication of biological vasculature, but rather the realization of suitable spatial distributions of metabolic activity within the fully developed tissue model.

Third, engineered tissue systems require reliable long-term operation of the perfusion network over extended culture durations. Since tissue maturation and experimental operation may extend over several weeks, the supply network must remain robust against operational instabilities such as flow maldistribution and commonly observed bubble-induced channel blockage \cite{krishnakumar2023organ,pereiro2019nip,huang2020eliminating}. Together, these three design considerations establish a \emph{functional design philosophy} for complex supply networks in large three-dimensional tissue models.

If \textit{in vivo} vascular geometries are merely replicated, the resulting metabolic demand–supply ratio, $\gamma$, will inevitably differ from native tissues because of the distinct properties of the culture medium and hydrogel extracellular matrix.
Instead, in the present work, these transport-constrained design principles are applied to derive mathematical design laws and values of geometric and operational parameters of a non-hierarchical Cartesian supply network. The Cartesian architecture is selected for its operational robustness through secondary flow pathways and its compatibility with scalable biofabrication and additive manufacturing methods as previously discussed \cite{bonart2025computational}.

\section{Methodology}
\subsection{Tissue-independent mathematical model}

\begin{figure*}
    \centering
    \includegraphics[width=0.75\linewidth]{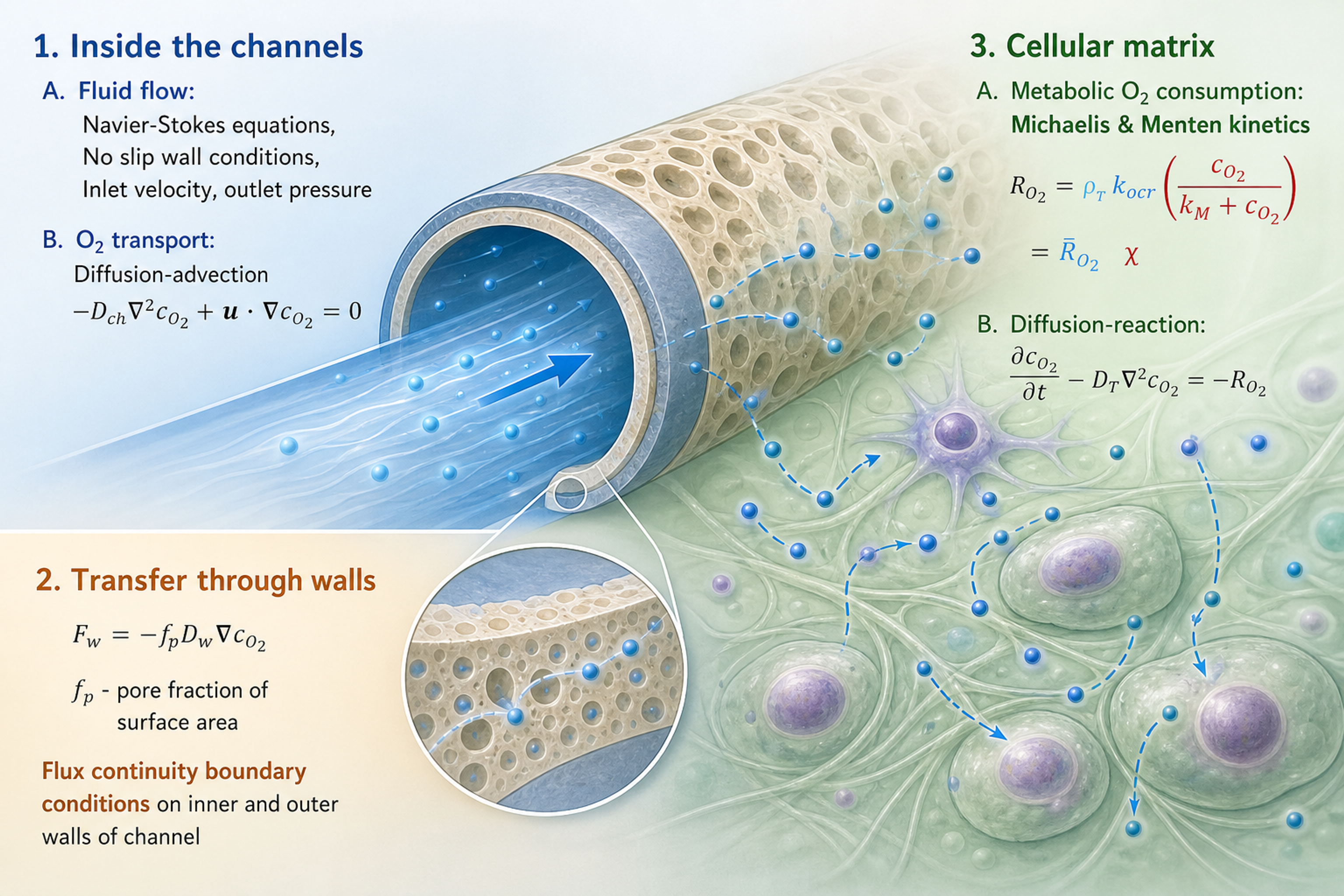}
    \caption{Schematic representation of the mathematical model for oxygen (of concentration $c_{O_2}$) transport in the tissue model \cite{bonart2025computational}. Diffusivity of the species in the culture medium moving with a velocity $\mathbf{u}$ inside the channel, in the channel walls and the cellular matrix are, $D_{ch}$, $D_{w}$ and $D_T$, respectively. Tissue parameters are defined as specified in table \ref{tab:dataFromLiter} and the cellular metabolism is represented using the cell density dependent nonlinear Michaelis-Menten two-step chemical reaction kinetics. Refer to the Supplementary Information for the complete description of the dimensional mathematical equations of any metabolic species transport. (color online)}
    \label{fig:MathModel_schematic}
\end{figure*}

The tissue model comprises three coupled transport domains: (i) the cellular matrix surrounding the supply network, (ii) the aqueous culture medium flowing through the perfusable channels, and (iii) the porous channel walls separating these two regions. A schematic illustration of the coupled transport processes is shown in Fig.~\ref{fig:MathModel_schematic} in-line with our previous work \cite{bonart2025computational}, while the complete derivation and numerical implementation are provided in the Supplementary Information.

Within the cellular matrix, species transport was modeled using steady-state diffusion--reaction equations coupled with Michaelis--Menten oxygen consumption kinetics, a standard representation of the metabolic oxygen consumption \cite{magliaro2019allometric,khakpour2017oxygen,johnson2011original,lineweaver1934determination}. Inside the supply channels, transport occurs through combined axial advection and molecular diffusion in the flowing culture medium. Across the channel walls of thickness $t_w$, transport is governed by diffusion through both the permeable wall material and discrete fabricated pores occupying a surface area fraction $f_p$ of the channel wall, depending on the materials and methods of biofabrication employed. Accordingly, the effective wall diffusivity for species $i$ is expressed as
\begin{align}
    D_{i,we}=f_p D_{i,ch}+D_{i,w},
\end{align}
where $D_{i,ch}$ and $D_{i,w}$ denote the species diffusivities in the channel fluid and wall material, respectively. The corresponding effective wall permeability is $\Pi_i = D_{i,we}/t_w$.

Using the characteristic oxygen consumption length scale $\lambda_c$ (Eq.~\ref{eq:consumption_length}), the governing equations were nondimensionalized to obtain a tissue-independent transport formulation. For a metabolic species $i$ with concentration $c_{i,T}$ and diffusivity $D_{i,T}$ in the tissue cellular matrix, the nondimensional transport equation becomes
\begin{align}\label{eq:nondim_O2_tissue}
    \hat{\nabla}^2 \hat{c}_{i,T}
    =
    \left(
    \frac{M_i}{6}
    \frac{D_{O_2,T}}{D_{i,T}}
    \right)\chi,
    \qquad
    \chi=\frac{\hat{c}_{O_2,T}}{1+\hat{c}_{O_2,T}},
\end{align}
where $\hat{\nabla}=\lambda_c \nabla$ is the scaled gradient operator and $\hat{c}_{i,T}=c_{i,T}/k_M$ is the dimensionless concentration scaled by the tissue-specific Michaelis constant $k_M$.
The stoichiometric coefficient $M_i$ is defined considering the aerobic cellular metabolism reaction
\begin{align}\label{eq:Stoichio_metabolism}
    \mathrm{C}_6\mathrm{H}_{12}\mathrm{O}_6
    +6\mathrm{O}_2
    \longrightarrow
    6\mathrm{CO}_2
    +6\mathrm{H}_2\mathrm{O}.
\end{align}
Accordingly, the values of $M_i$ for glucose, $\mathrm{O}_2$, $\mathrm{CO}_2$, and $\mathrm{H}_2\mathrm{O}$ are $1$, $6$, $-6$, and $-6$, respectively.

Inside the hollow cylindrical supply channels of inner and outer radii $r_{ch}^{(i)}$ and $r_{ch}^{(o)}$, fluid transport is modeled using Navier-Stokes equations for the Newtonian fluid. The species transport within the channels was modeled using the advection--diffusion equation under fully developed laminar flow conditions. The inlet velocity and oxygen concentration of the culture medium are denoted by $u_0$ and $c_0$, respectively. Using the dimensionless cylindrical coordinates $\tilde{r}=r/r_{ch}^{(i)},
    \tilde{z}=z/L$, dimensionless velocity $\tilde{\mathbf{u}}_z=\mathbf{u}_z/u_0$, axial velocity $\tilde{u}_z=u_z/u_0$, dimensionless pressure $\tilde{P}=P/P_0$ and dimensionless species concentration with the channel $\tilde{c}_{i,ch}=c_{i,ch}/c_0$, the governing transport equations for flow inside the channel becomes:
\begin{align}\label{eq:NS_momentum,mass}
    \mathrm{Re}\,(\tilde{\mathbf{u}} \cdot \tilde{\nabla}) \tilde{\mathbf{u}} = -\tilde{P}_0 \tilde{\nabla} \tilde{P}+ \tilde{\nabla}^2 \tilde{\mathbf{u}}; \quad \tilde{\nabla} \cdot \tilde{\mathbf{u}}= 0,
\end{align} with a no-slip boundary condition at the inner channel walls.
\begin{align}\label{eq:NS_Noslip_innerWall}
   \tilde{\mathbf{u}}&= 0, \quad  \text{at } \tilde{r}=1.
\end{align} 
Here, $\mathit{Re} = 2\rho u_0 r_{ch}^{(i)}/\mu$ is the Reynolds number for $\rho$ and $\mu$ are the density and viscosity of the culture medium, respectively; and $\tilde{P}_0=P_0L/\mu u_0$. 
The Hagen-Poiseuille velocity profile is a solution to the Navier-Stokes equations for the fully developed axial flow inside rigid cylindrical channels. The corresponding dimensional value of pressure drop in a channel of length $L$ with a flow rate of $Q$ is
\begin{align}\label{eq:prdrop_flowate}
    \Delta P =  \frac{8 \mu L Q}{\pi ({r_{ch}^{(i)}})^4}.
\end{align}
The the flow can be defined in terms of the magnitude of the mean velocity in a channel at the inlet of the network, $u_0$, as .

Similarly, the governing transport equations for species inside the channel becomes:
\begin{align}
\frac{D_{i,ch}}{D_{O_2,ch}}
\left[
\pdv[2]{\tilde{c}_{i,ch}}{\tilde{z}}
+
\frac{(L/r_{ch}^{(i)})^2}{\tilde{r}}
\pdv{}{\tilde{r}}
\left(
\tilde{r}
\pdv{\tilde{c}_{i,ch}}{\tilde{r}}
\right)
\right] 
-
Pe\,\tilde{u}_z
\pdv{\tilde{c}_{i,ch}}{\tilde{z}}
=0,
\label{eq:Nondim_species_inside_channel}
\end{align}
where the Péclet number is defined as $ Pe\!=\!u_0L/D_{O_2,ch}$.

Species exchange through the porous channel walls was modeled using continuity of diffusive flux between the flowing medium inside the channel and the surrounding cellular matrix. Defining the dimensionless wall flux and permeability as $\hat{F}_{i,w}\!=\!F_{i,w}/(\overline{R}_{O_2}\lambda_c),\,  \hat{\Pi}_i\!=\!\Pi_i/(D_{O_2,T}/\lambda_c)$ the nondimensional interfacial boundary conditions become
\begin{align}
    \pdv{\hat{c}_{i,T}}{\hat{r}}
    &=
    -\gamma
    \left(
    \frac{D_{O_2,T}}{D_{i,T}}
    \right)
    \hat{F}_{i,w},
    \qquad
    \text{at }
    \hat{r}=\hat{r}_{ch}^{(o)},
    \label{eq:BC_outerwall_species_fluxes}
    \\
    \pdv{\tilde{c}_{i,ch}}{\tilde{r}}
    &=
    -\gamma
    \frac{\hat{r}_{ch}^{(i)}}{\hat{c}_0}
    \left(
    \frac{D_{O_2,T}}{D_{i,ch}}
    \right)
    \hat{F}_{i,w},
    \qquad
    \text{at }
    \tilde{r}=1.
    \label{eq:BC_innerwall_species_fluxes}
\end{align}
From this nondimensional formulation two principal transport parameters governing supply geometric adequacy and the supply for tissue viability are identified: the oxygen demand--supply ratio $\gamma$ (Eq.~\ref{eq:demand-supplyRatio}) and the normalized inlet oxygen concentration $\hat{c}_0=c_0/k_M$, respectively. Together, these parameters characterize the interplay between tissue metabolic demand, supply-network geometry, and perfusion conditions. The full derivation of the nondimensional governing equations and associated boundary conditions is provided in the Supplementary Information.

The species distributions inside the supply channels and within the surrounding cellular matrix are intrinsically coupled through trans-wall mass transfer. Consider a primary channel of length $L$, extending from the inlet reservoir at $\tilde{z}=0$ to the outlet reservoir at $\tilde{z}=1$.
Assuming a separable concentration field $\tilde{c}_{i,ch}(\tilde{r},\tilde{z})$ within the channel, integration of Eq.~\ref{eq:Nondim_species_inside_channel} over the channel volume, $\int_0^{1}\int_0^{1}(.)\,2\pi \tilde{r}\, d\tilde{r}\, d\tilde{z}$, yields the integral transport balance
\begin{align}\label{eq:integral_eq_1_refined}
    &\int_0^{1}
    \tilde{r}
    \left[
    \pdv{\tilde{c}_{i,ch}}{\tilde{z}}
    \right]_{\tilde{z}=0}^{\tilde{z}=1}
    d\tilde{r}
    +
    \left(
    \frac{L}{r_{ch}^{(i)}}
    \right)^2
    \int_0^{1}
    \left(
    \pdv{\tilde{c}_{i,ch}}{\tilde{r}}
    \Bigg|_{\tilde{r}=1}
    \right)
    d\tilde{z}
    -
    Pe
    \left(
    \frac{D_{O_2,ch}}{D_{i,ch}}
    \right)
    \left[ \int_0^{1}
    \tilde{r}\tilde{u}_z \tilde{c}_{i,ch} d\tilde{r}  \right]_{\tilde{z}=0}^{\tilde{z}=1}
    =0,
\end{align}
as derived in Appendix~\ref{append:integral}.

The second term in Eq.~\ref{eq:integral_eq_1_refined} is from the species radial diffusive transport inside the channel and can be related to the dimensionless wall-transfer flux $\hat{F}_{i,w}$ using the interfacial condition in Eq.~\ref{eq:BC_innerwall_species_fluxes}. Rearrangement yields an overall species balance between radial transfer to the cellular matrix and net axial transport within the channel:
\begin{align}
   2\pi \int_0^{1} \hat{F}_{i,w}\, d\tilde{z}
   =
   2\pi
   \left[
   \int_0^{1}
   \tilde{r}
   \left(
   \widehat{Pe}\,\tilde{u}_z\tilde{c}_{i,ch}
   -
   \beta
   \pdv{\tilde{c}_{i,ch}}{\tilde{z}}
   \right)
   d\tilde{r}
   \right]_{\tilde{z}=1}^{\tilde{z}=0},
   \label{eq:specieswithModifPe}
\end{align}
where
\begin{align}\label{eq:modifPe}
    \widehat{Pe}
    =
    Pe\,\beta,
    \qquad
    \beta
    =
    \frac{\hat{c}_0\hat{r}_{ch}^{(i)}}{\hat{\lambda}_s}
    \frac{1}{\hat{L}^2}
    \left(
    \frac{D_{O_2,ch}}{D_{O_2,T}}
    \right).
\end{align}

The modified Péclet number $\widehat{Pe}$ and coefficient $\beta$, with $\hat{L}\!=\!L/\lambda_c$, quantify the relative contributions of axial advection and diffusion within the channel with respect to metabolic consumption (or generation) of species in the surrounding cellular matrix. These dimensionless parameters therefore provide a direct connection between network geometry, perfusion conditions, and tissue metabolic demand, and form the basis for the transport-limited design analysis presented in the following sections. Overall, This nondimensional framework enables a tissue-independent modeling of species and fluid transport and their correlations in a tissue model for any supply network geometry and operational parameters. 

\subsection{Minimal supply network geometry: Cartesian grid structure}

A primary objective of this study is to analyze and optimize a metabolically efficient supply network geometry that is simple to fabricate, scalable, and operationally robust for future realization. In our previous work, multiple tissue-unit geometries encapsulated by embedded supply networks were analyzed, including spherical, cuboidal, and rhombic dodecahedral configurations \citep{bonart2025computational}. This study indicates, cuboidal tissue units supplied by a Cartesian grid network provide well-regulated metabolic activity and flow distributions. Accordingly, the present study considers a Cartesian grid supply network, as shown in Fig. \ref{fig:FunctionalDesignScheme} (right), comprising parallel primary channels connected external culture-medium reservoirs as inlet and outlet, interconnected by transverse secondary channels containing stagnant fluid under ideal operating conditions without primary-channel blockage (elaborated in \citet{bonart2025computational}). This architecture partitions the engineered tissue into geometrically identical cubic lattice units and provides important operational advantages, including resilience to localized primary-channel blockages through alternative transport pathways enabled by the secondary channels. In addition, Cartesian grid networks are compatible with multiple established biofabrication strategies and have demonstrated the structural stability required for engineered tissue constructs \citep{grebenyuk2019engineering,miller2012rapid,metzger1976influence}.

While modeling the species transport behavior in this tissue model with the perspective of optimizing the design, a conservative steady-state network operating to cater a fully matured tissue construct, the species transport contributions from the secondary channels can be neglected. This enables estimating the required primary channel dimensions and inter-channel spacing, which together determine the characteristic cubic tissue-unit size, based on the metabolic requirements of the cubic cellular matrix. Owing to geometric symmetry, the transport analysis can therefore be restricted to one-quarter of the cuboidal cellular matrix domain surrounding a primary channel, with no-flux boundary conditions imposed on the outer tissue boundaries.
This reduced-order representation is particularly valid when the species concentration along the inner channel wall remains nearly uniform throughout the channel length, such that axial transport within the channel dominates over radial species loss to the surrounding tissue. Under these conditions, the modified Péclet number satisfies $\widehat{Pe}\gg1$, and the inlet species concentration effectively equal to that at the inner boundary of the channel walls.

On the other hand, the influence of the secondary channels, particularly under conditions involving localized blockage of a primary channel, is investigated through full three-dimensional simulations of the network, as well as, the cellular matrix systems. For the flow simulations, the inlet velocity ($u_0$) and outlet pressure ($P_0$) are prescribed at the corresponding reservoir connections. To analyze the resulting species distributions and metabolic activity within the cellular matrix under the condition $\widehat{Pe}\gg1$, particularly for highly permeable channel walls or channels fabricated using casted or sacrificial materials, a uniform species concentration is imposed along the outer surfaces of all channel segments, except at locations where transport is obstructed by localized blockages, such as trapped gas bubbles. No-flux boundary conditions are applied on the external casing walls of the tissue construct.

\begin{table}[t]\centering
\caption[Species data from literature]{Data for primary species involved in the aerobic cellular metabolism.} \label{tab:SpeciesDataFromLiter}
\scriptsize
\begin{tabular}{|c|c|c|c|}\toprule
\textbf{Species data}
& \textbf{O$_2$}
& \textbf{CO$_2$} & \textbf{Glucose} 
\\
\hline
Inter-cellular diffusivity [m$^2$s$^{-1}$]
& $2.5 \times 10^{-10}$ - $10^{-9}$ $^[$\cite{mcmurtrey2016analytic,magliaro2019oxygen,figueiredo_assessing_2018}$^]$ &  $5 \times 10^{-10}$ - $10^{-9}$ $^[$\cite{geers2000carbon}$^]$ & $10^{-10}$  $^[$\cite{davis2007vitro}$^]$ \\
\hline
Typical dissolved concentration in blood capillaries \textit{in vivo} [mM]
& $5$-$10$ $^[$\cite{mcmurtrey2016analytic}$^]$ (arterial) &  $1.4-2.4$ $^[$\cite{geers2000carbon}$^]$  (venous) & $5$-$6$ $^[$\cite{mcmurtrey2016analytic}$^]$ (arterial)\\
\hline
Typical dissolved concentration in aqueous culture medium [mM]
& $0.6$-$1.2$ & $<32$ $^[$\cite{dean1999lange}$^]$ & $1-200$ \\
\hline
Typical cellular metabolic limit [mM]& $>10^{-4}$-$10^{-2}$ $^[$\cite{magliaro2019oxygen,coronel2017mitigating}$^]$ (hypoxia) & $<4$ $^[$\cite{hotter2004low}$^]$ (hypercapnia)& $0.03$ $^[$\cite{weil2009high}$^]$\\
\hline
\end{tabular}
\end{table}

The analysis considers a broad range of metabolic and transport parameters representative of different tissues and molecular species, as summarized in Tables~\ref{tab:dataFromLiter} and \ref{tab:SpeciesDataFromLiter}. Numerical solutions of the two- and three-dimensional mathematical models are obtained using the finite element method (FEM) implemented in COMSOL Multiphysics. The governing equations are discretized using unstructured triangular meshes for the 2D domains and tetrahedral meshes for the 3D domains, with linear basis functions employed throughout. Steady-state solutions are computed using a Newton-based nonlinear solver.
Owing to the limited availability of experimental data on spatial distributions of oxygen or metabolic activity within tissue constructs containing complex three-dimensional supply networks, the proposed transport--metabolism framework is validated against published experimental observations on tumor spheroids and midbrain organoids reported by \citet{grimes2014method} and \citet{magliaro2019allometric}, respectively, as discussed in the Appendix \ref{append:validation}. Mesh independence of all reported simulation results is additionally verified.

Additional details of the simulation setup, numerical implementation, and solver configuration are provided in the Supplementary Information.

\section{Results and Analysis}

\subsection{Cellular metabolic activity in a tissue segment}
\subsubsection{Minimum metabolic activity}\label{subsec:step1_species_in_unitcell}

\begin{figure*}
\centering
\begin{tikzpicture}
  \sbox0{\includegraphics[width=1.5in]{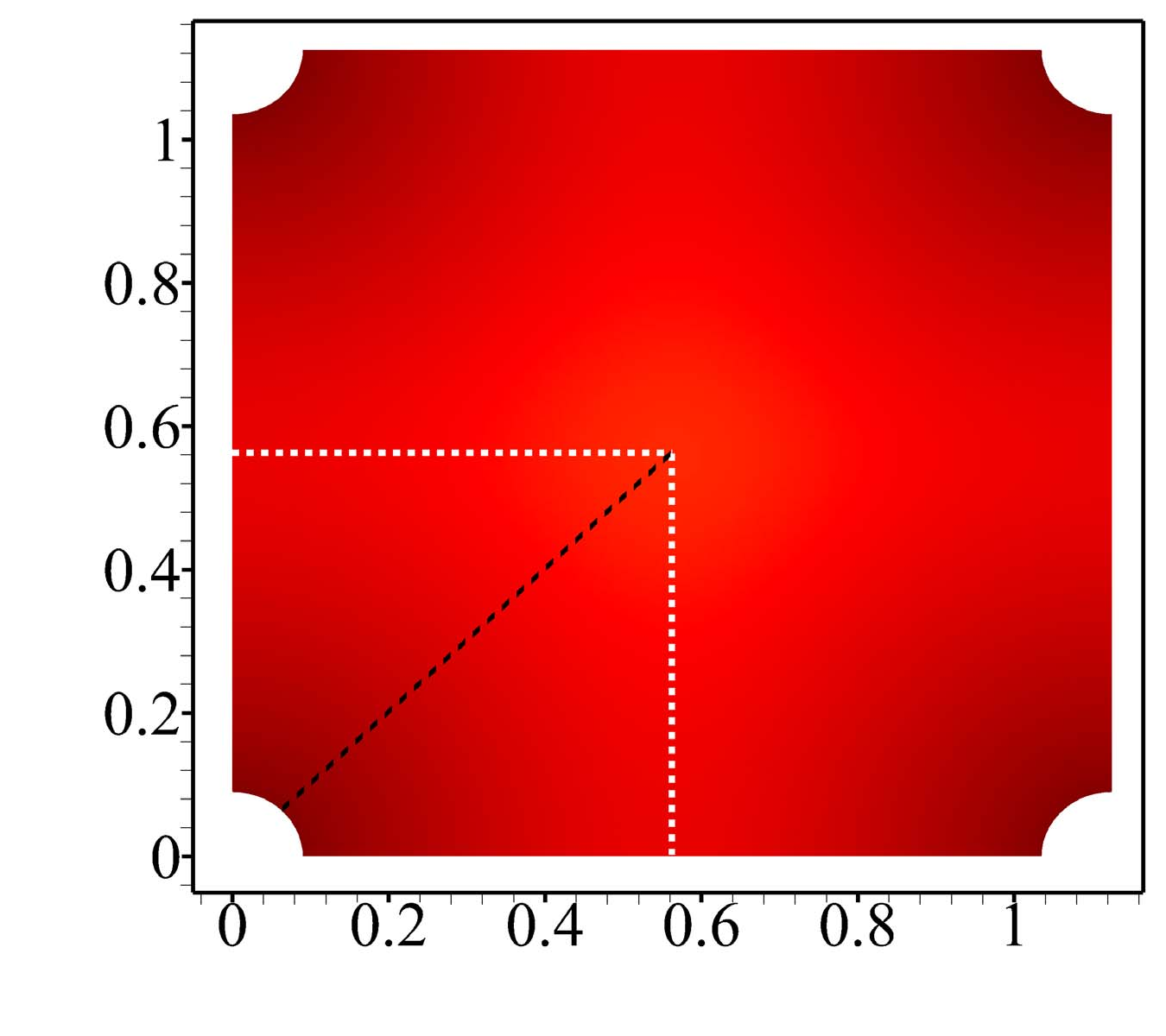} } 
  \node[above right,inner sep=0pt] at (0,0)  {\usebox{0}};
  \node[black] at (0.6\wd0,0.01\ht0) {mm};
  \node[black,rotate=90] at (0.01\wd0,0.58\ht0) {mm};
  \node[black] at (0.02\wd0,0.95\ht0) {(a)};
  \label{fig:2A}
\end{tikzpicture}
\begin{tikzpicture}
  \sbox0{\includegraphics[width=1.5in]{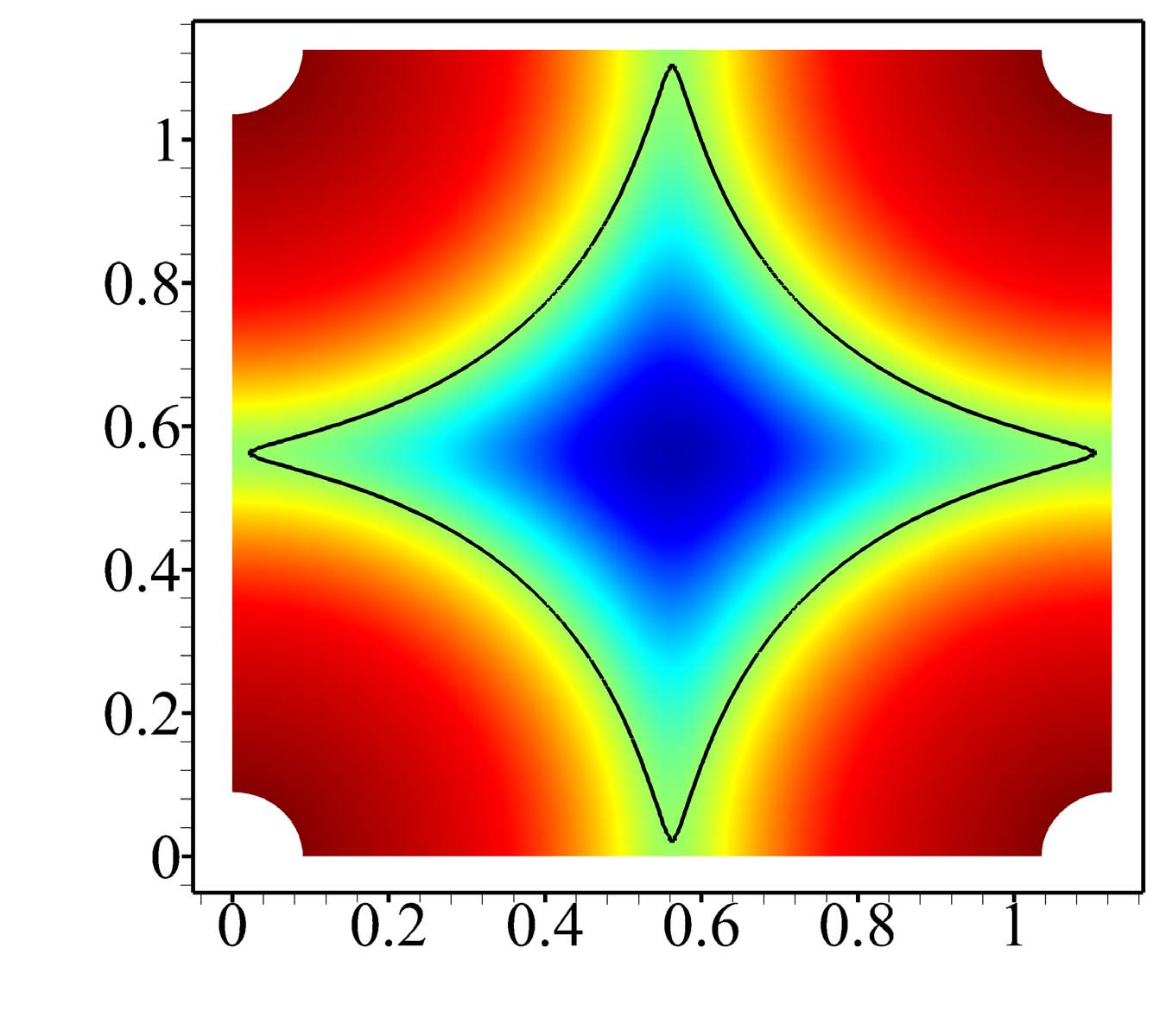}  } 
  \node[above right,inner sep=0pt] at (0,0) {\usebox{0}};
  \node[black] at (0.6\wd0,0.01\ht0) {mm};
  \node[black,rotate=90] at (0.01\wd0,0.58\ht0) {mm};
  \node[black] at (0.02\wd0,0.95\ht0) {(b) };
  \node[white,rotate=0] at (0.58\wd0,0.56\ht0) {Hypoxic region};
  \node[black,rotate=0] at (0.45\wd0,0.75\ht0) {$c_H$};
  \label{fig:2B}
\end{tikzpicture}
\begin{tikzpicture}
  \sbox0{\includegraphics[width=0.4in, height=1.5in]{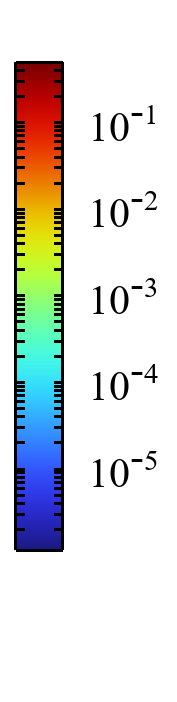} } 
  \node[above right,inner sep=0pt] at (0,0)  {\usebox{0}};
\end{tikzpicture}
\begin{tikzpicture}
  \sbox0{\includegraphics[width=1.5in]{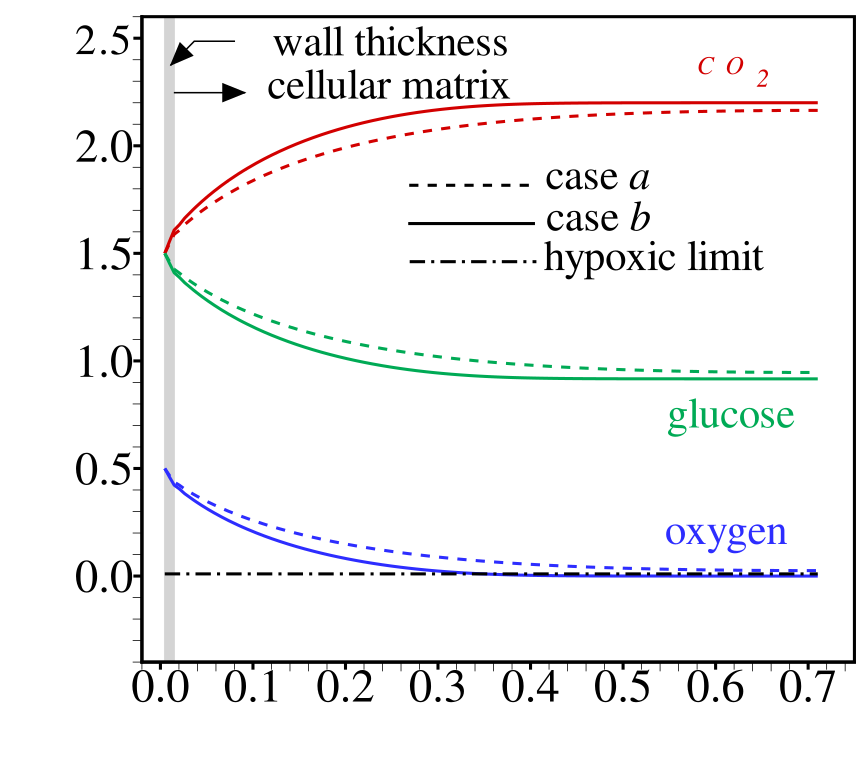}} 
  \node[above right,inner sep=0pt] at (0,0)  {\usebox{0}};
  \node[black] at (0.57\wd0,0.01\ht0) {distance [mm]};
  \node[black,rotate=90] at (0.01\wd0,0.5\ht0) {$c_i$ (mM)};
  \node[black] at (0.02\wd0,0.95\ht0) {(c) };
  \label{fig:2C}
\end{tikzpicture}
\begin{tikzpicture}
  \sbox0{\includegraphics[width=1.75in]{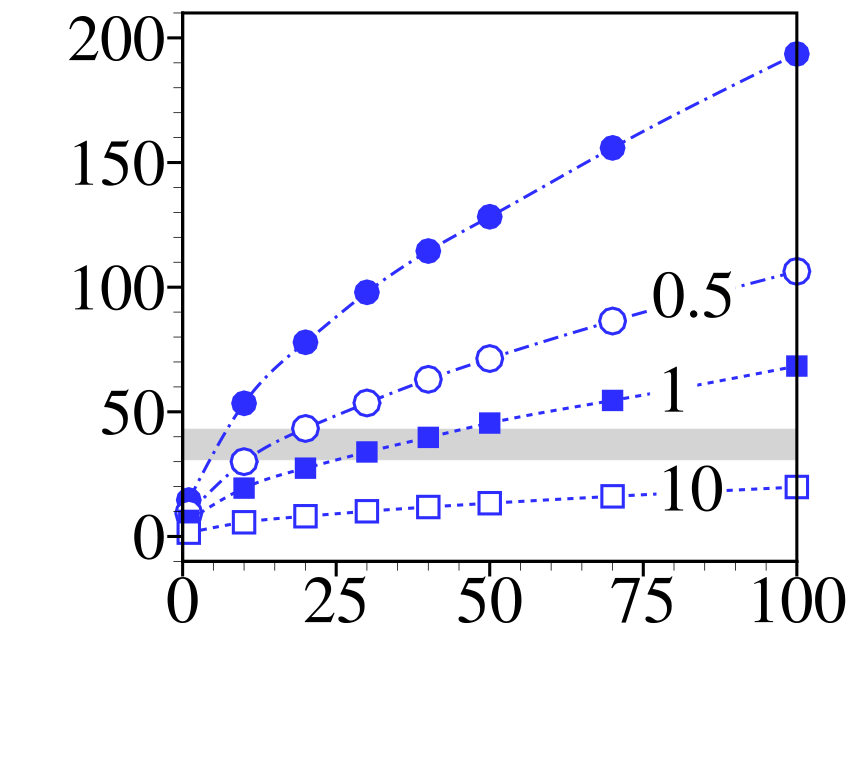}} 
  \node[above right,inner sep=0pt] at (0,0)  {\usebox{0}};
  \node[black] at (0.75\wd0,0.86\ht0) {$\hat{r}_p^{(o)}\!=\!0.2$};
  \node[black] at (0.6\wd0,0.13\ht0) {$\hat{c}_0$};
  \node[black] at (0.4\wd0,0.9\ht0) {$\hat{c}_H\!=\!0.05$};
  \node[black] at (0.38\wd0,0.78\ht0) {$\hat{\Pi}_{O_2}\!=\!5$};
  \node[black,rotate=90] at (0.01\wd0,0.58\ht0) {$\gamma_H$};
  \node[black] at (0.02\wd0,0.99\ht0) {(d)};
  \label{fig:2D}
\end{tikzpicture}
\begin{tikzpicture}
  \sbox0{\includegraphics[width=1.75in]{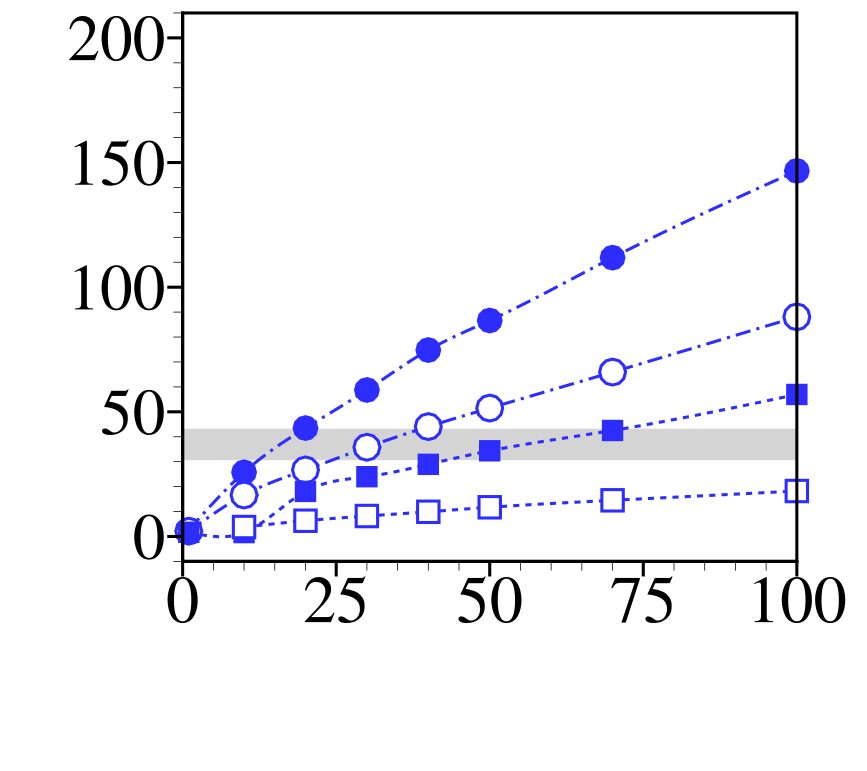}} 
  \node[above right,inner sep=0pt] at (0,0)  {\usebox{0}};
  \node[black] at (0.6\wd0,0.13\ht0) {$\hat{c}_0$};
  \node[black,rotate=90] at (0.01\wd0,0.58\ht0) {$\gamma_H$};
  \node[black] at (0.4\wd0,0.9\ht0) {$\hat{c}_H\!=\!0.5$};
  \node[black] at (0.4\wd0,0.78\ht0) {$\hat{\Pi}_{O_2}\!=\!5$};
  \node[black] at (0.02\wd0,0.99\ht0) {(e)};
  \label{fig:2E}
  \end{tikzpicture}
\begin{tikzpicture}
  \sbox0{\includegraphics[width=1.75in]{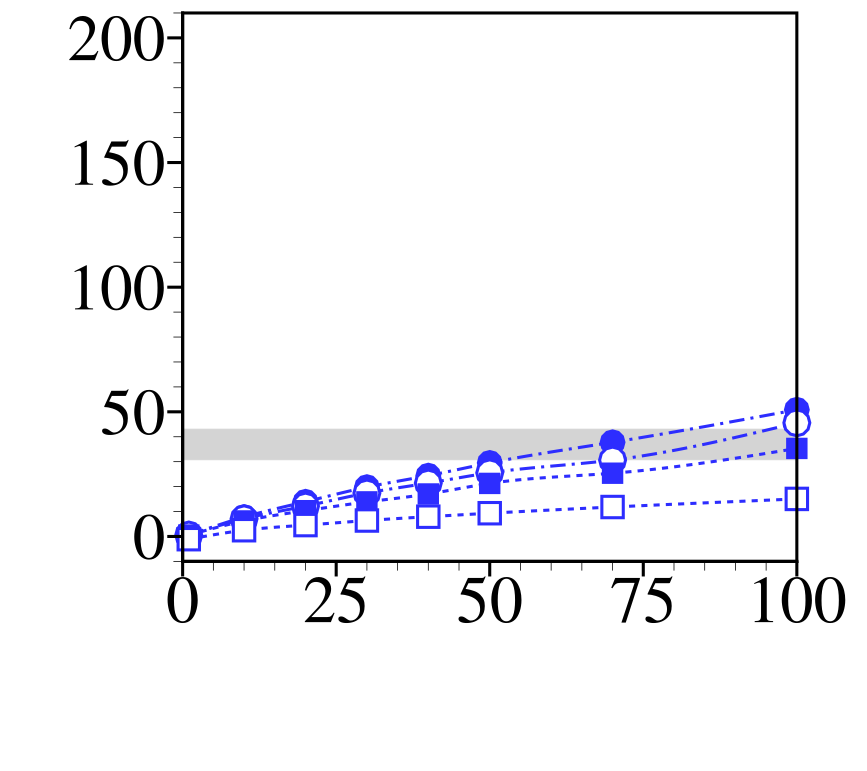}} 
  \node[above right,inner sep=0pt] at (0,0)  {\usebox{0}};
  \node[black] at (0.6\wd0,0.13\ht0) {$\hat{c}_0$};
  \node[black,rotate=90] at (0.01\wd0,0.58\ht0) {$\gamma_H$};
  \node[black] at (0.4\wd0,0.9\ht0) {$\hat{c}_H\!=\!0.5$};
  \node[black] at (0.42\wd0,0.78\ht0) {$\hat{\Pi}_{O_2}\!=\!0.5$};
  \node[black] at (0.02\wd0,0.99\ht0) {(f)};
  \label{fig:2F}
\end{tikzpicture}
\caption[Species transport and hypoxic design limits in a cubic tissue unit]{
Distribution of metabolic species and corresponding hypoxic design limits in a representative cubic tissue unit supplied by primary channels. 
(a,b) Spatial oxygen concentration distributions in a two-dimensional cross-sectional plane orthogonal to the primary channels for two different sets of tissue metabolic parameters, as described in Section~\ref{subsec:step1_species_in_unitcell}. The color scale is logarithmic. In panel (b), the black contour denotes the hypoxic oxygen concentration threshold ($c_H$), enclosing the hypoxic region within the tissue. The white dashed lines in panel (a), together with the domain boundaries, identify one-quarter of the symmetric computational domain. 
(c) Variation of oxygen, glucose, and carbon dioxide concentrations along the diagonal line extending from the inner channel-wall surface, through the channel thickness, to the center of the tissue unit, as indicated by the black dashed line in panel (a). 
(d--f) Variation of the tissue-independent critical oxygen demand--supply ratio above which hypoxic occurs ($\gamma_H$) with normalized inlet oxygen concentration ($\hat{c}_0$), for different values of normalized channel outer radius ($\hat{r}_{p}^{(o)}$), normalized channel-wall permeability ($\hat{\Pi}_{O_2}$), and normalized cellular hypoxic threshold concentration ($\hat{c}_H$). The shaded regions indicate the approximate range of $\gamma$ corresponding to representative \textit{in vivo} tissues. (color online)
}
\label{fig:species_unitcell}
\end{figure*}

The spatial oxygen distribution within a representative two-dimensional tissue plane orthogonal to the primary supply channels is shown in Fig.~\ref{fig:species_unitcell}a. Unless otherwise stated, the tissue metabolic parameters used in this analysis are $k_M = 0.005~\mathrm{mM}$, $\rho_T = 1\times10^{14}~\mathrm{cells\,m^{-3}}$, $k_{ocr}=1\times10^{-17}~\mathrm{mol\,s^{-1}\,cell^{-1}}$, and a hypoxic threshold concentration of $c_H = 0.01~\mathrm{mM}$. The diffusivities of oxygen, carbon dioxide, and glucose within the cell-containing compartment are taken as $D_{O_2,T}=7\times10^{-10}~\mathrm{m^2\,s^{-1}}$, $D_{CO_2,T}=5\times10^{-10}~\mathrm{m^2\,s^{-1}}$, and $D_{G,T}=1\times10^{-10}~\mathrm{m^2\,s^{-1}}$, respectively (refer Table \ref{tab:SpeciesDataFromLiter}). The primary channels possess an outer radius of $100~\mathrm{\mu m}$ and a wall thickness of $10~\mathrm{\mu m}$, with a center-to-center spacing between neighboring parallel channels of $s=1.125~\mathrm{mm}$.
For demonstration, the effective diffusivities of the channel wall are assumed to be one-quarter of the corresponding diffusivities in the aqueous culture medium inside the channel, yielding $D_{O_2,w}=5.1\times10^{-9}~\mathrm{m^2\,s^{-1}}$, $D_{CO_2,w}=5\times10^{-10}~\mathrm{m^2\,s^{-1}}$, and $D_{G,w}=2\times10^{-10}~\mathrm{m^2\,s^{-1}}$. The oxygen and glucose concentrations prescribed at the inner channel-wall surfaces are $0.5~\mathrm{mM}$ and $1.5~\mathrm{mM}$, respectively.

Under these conditions, the oxygen concentration reaches its minimum value at the center of the tissue unit while remaining above the hypoxic threshold concentration $c_H$, as shown in Fig.~\ref{fig:species_unitcell}a. 
A corresponding analysis for a higher cellular density of $\rho_T = 2.5\times10^{14}~\mathrm{cells\,m^{-3}}$, while maintaining all other parameters unchanged, is presented in Fig.~\ref{fig:species_unitcell}b. In this case, the oxygen concentration within regions farther from the supply channels falls below the hypoxic threshold, indicated by the black contour. These results demonstrate the strong sensitivity of tissue viability to variations in metabolic demand and highlight the necessity of tailoring network geometry to the metabolic characteristics of the target tissue construct.

The left-lower quadrant, delineated by the white dashed lines in Fig. \ref{fig:species_unitcell}a and the domain edges, serves as a representative region of the tissue model. The spatial variation of metabolic species concentrations along the diagonal of the tissue plane, indicated by the dashed line is shown for both tissue cases in Fig.~\ref{fig:species_unitcell}c. Owing to the small channel-wall thickness, the concentrations of all species at the outer wall surface remain nearly identical in both cases. Cellular metabolism leads to progressive oxygen and glucose depletion away from the channel walls, accompanied by accumulation of $\mathrm{CO}_2$ within the tissue interior. Nevertheless, the predicted $\mathrm{CO}_2$ concentrations remain below typical hypercapnia thresholds reported in Table~\ref{tab:SpeciesDataFromLiter}, indicating that hypoxia constitutes the dominant transport limitation for the engineered tissue system. This behavior is consistent with prior literature \citet{place2017limitations} and primarily arises from the relatively low oxygen carrying capacity of aqueous culture media compared with blood-based transport systems.

Correspondingly, for a given set of metabolic and transport parameters, there exists a maximum allowable lattice spacing $s$ beyond which hypoxic regions emerge within the tissue domain. This limiting spacing is referred to as the hypoxic size, $s_H$.
A tissue-independent set of dimensionless parameters governing the hypoxic size includes the maximum oxygen demand--supply ratio while avoiding hypoxia $\gamma_H$, the normalized oxygen supply concentration $\hat{c}_0$, the normalized channel outer radius $\hat{r}_{p}^{(o)} = r_{p}^{(o)}/\lambda_c$, the normalized hypoxic threshold concentration $\hat{c}_H = c_H/k_M$, and the dimensionless channel-wall permeability $\hat{\Pi}_{O_2}$. Together, these parameters define the transport-design space of the supply network. Among them, $\gamma_H$, $\hat{r}_{p}^{(o)}$, and $\hat{\Pi}_{O_2}$ characterize the network geometric construction, whereas $\hat{c}_0$ and $\hat{c}_H$ correspond to operational conditions. Importantly, 
\begin{align}\label{eq:cartes_supplyLength}
   \gamma=\frac{s^3-\pi s (r_{p}^{(o)})^2}{2\pi r_{p}^{(o)}s \lambda_c}
\end{align}
provides a measure of the maximum hypoxia-free tissue size ($s_H$) from the $\gamma_H$ independent of the specific metabolic parameters and network morphology. 

The critical oxygen demand--supply ratio required to avoid hypoxia, $\gamma_H$, is determined from oxygen transport simulations spanning a wide range of model parameters, as presented in Figs.~\ref{fig:species_unitcell}d--\ref{fig:species_unitcell}f. The analysis considers an operational range of $1 \leq \hat{c}_0 \leq 100$, highlighting the strong dependence of the hypoxic size on the supplied oxygen concentration. The parameter $\gamma_H$ varies approximately linearly with $\hat{c}_0$, with only slight nonlinear behavior observed in the regime $\hat{c}_0 \sim 1$, where Michaelis--Menten saturation effects become significant.

Although increasing the normalized outer channel radius $\hat{r}_{ch}^{(o)}$ intuitively enlarges the dimensional hypoxic size $s_H$, it simultaneously increases the supply-network area fraction $\mathcal{A}$, thereby reducing the characteristic supply length scale $\lambda_s$ (Eq.~\ref{eq:supply_length}). As a result, the corresponding nondimensional parameter $\gamma_H$ decreases with increasing $\hat{r}_{ch}^{(o)}$, as shown in Fig.~\ref{fig:species_unitcell}b. The influence of the normalized cellular hypoxic threshold concentration $\hat{c}_H$ in reducing $\gamma_H$ is evident from the comparison between Figs.~\ref{fig:species_unitcell}d and \ref{fig:species_unitcell}e. Similarly, comparison of Figs.~\ref{fig:species_unitcell}e and \ref{fig:species_unitcell}f shows a modest reduction in hypoxic structural limit $\gamma$ with decreasing channel-wall permeability $\hat{\Pi}_{O_2}$, particularly in the regime $\hat{\Pi}_{O_2}\sim1$, where wall transport resistance becomes non-negligible.

\subsubsection{Spatial variation of metabolic activity}\label{sec:step3}
\begin{figure}
\centering
\begin{tikzpicture}
  \sbox0{\includegraphics[width=2in]{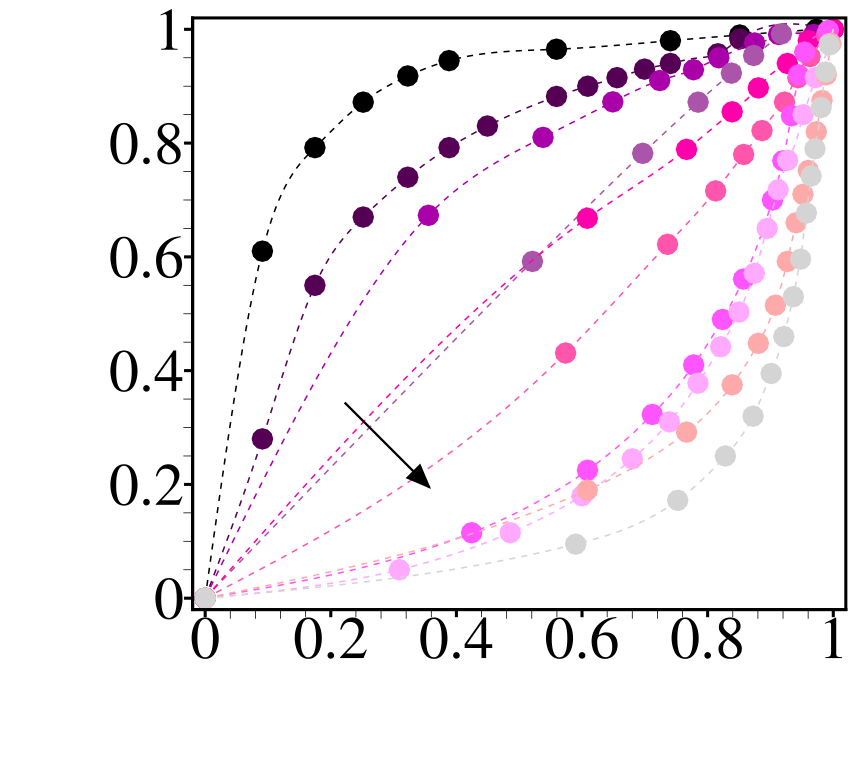} } 
  \node[above right,inner sep=0pt] at (0,0)  {\usebox{0}};
  \node[black] at (0.6\wd0,0.08\ht0) {$\chi_n$};
  \node[black,rotate=90] at (0.01\wd0,0.58\ht0) {$V_c$};
  \node[black] at (0.02\wd0,0.95\ht0) {(a) };
  \node[black,rotate=50] at (0.32\wd0,0.85\ht0) {$62$};
  \node[black,rotate=45] at (0.85\wd0,0.33\ht0) {$1.3$};
  \node[black,rotate=45] at (0.65\wd0,0.6\ht0) {$\kappa=7$};
\end{tikzpicture}
\begin{tikzpicture}
  \sbox0{\includegraphics[width=2in]{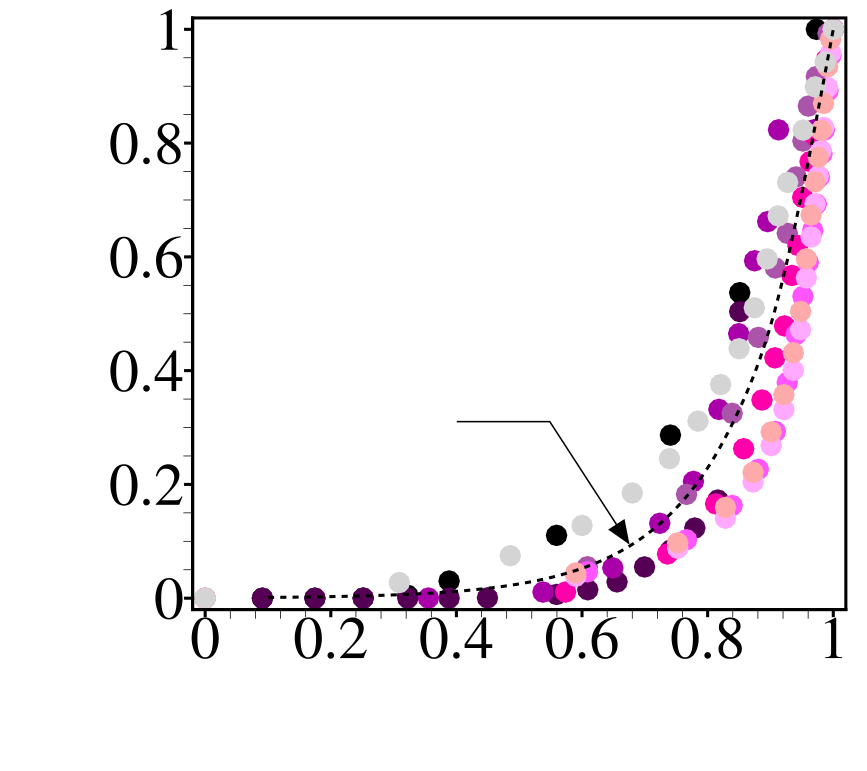} } 
  \node[above right,inner sep=0pt] at (0,0)  {\usebox{0}};
  \node[black] at (0.6\wd0,0.08\ht0) {$\chi_n$};
  \node[black,rotate=90] at (0.01\wd0,0.58\ht0) {$V_c^\kappa$};
  \node[black] at (0.02\wd0,0.95\ht0) {(b) };
  \node[black,rotate=0] at (0.55\wd0,0.5\ht0) {$10^{ 3\left( \chi_n -1 \right)}$};
\end{tikzpicture}
 \caption{ Tissue-independent cellular population distribution based on their metabolic activity. Variation of (a) cumulative fraction of tissue volume $V_c$, and (b) its functional involving design parameters, with the normalized nondimensional metabolic rate $\chi_n$, for various combinations of the values of network design parameters. The black dashed line in Figure b (based on Equation \ref{eq:distribution_metabolism}) indicates an empirical approximation for the different cases. (color online)}
\label{fig:metaboliv_population_curves}
\end{figure}

While the preceding analysis established the minimum supply conditions required to avoid hypoxia within the tissue construct, in the following, the spatial distribution of metabolic activity within the tissue is analyzed as a function of the governing transport and supply parameters.
The local oxygen consumption rate, represented by the nondimensional metabolic activity parameter $\chi$ (from Eq. \ref{eq:nondim_O2_tissue}), varies throughout the tissue domain according to the local oxygen availability. The influence of network geometry on this variation is characterized by the oxygen demand--supply ratio $\gamma$, while the influence of oxygen availability is quantified using the normalized oxygen supply margin,
\begin{align}
    \widehat{\Delta c}_0
    =
    \frac{c_0-c_H}{k_M}.
\end{align}
To compare metabolic activity distributions across different tissue and network configurations, the local metabolic activity is normalized as
\begin{align}
    \chi_n
    =
    \frac{\chi-\chi_{min}}
    {\chi_{max}-\chi_{min}},
\end{align}
where $\chi_{max}$ and $\chi_{min}$ denote the maximum and minimum metabolic activity within the tissue segment, respectively. A corresponding cumulative tissue-volume fraction, $V_c$, is defined as the fraction of the tissue volume exhibiting metabolic activity greater than a specified threshold value of $\chi_n$. This quantity may therefore be interpreted as the fraction of cells operating above a given normalized metabolic activity level.

Figure~\ref{fig:metaboliv_population_curves}a shows the variation of $V_c$ with $\chi_n$ over the range of design and operational parameters considered in the hypoxic sizing analysis (Figs.~\ref{fig:species_unitcell}d--\ref{fig:species_unitcell}f), for a representative channel wall permeability of $\hat{\Pi}_{O_2}\!\sim\!1$. The different curves correspond to distinct combinations of tissue and network parameters, demonstrating that substantially different metabolic activity distributions may arise even when the same minimum metabolic activity criterion is satisfied.
The upper set of curves corresponds to cases in which a large fraction of cells operates near the minimum, typically close to the hypoxic metabolic limit for a minimal design; Whereas the lower curves correspond to more uniform oxygen supply conditions in which most cells maintain metabolic activity close to the maximum value within the tissue segment. When the parameter combinations are recast in terms of the ratio $\kappa\!=\!\gamma/\widehat{\Delta c}_0$, the results collapse onto a nearly universal trend, as shown in Fig.~\ref{fig:metaboliv_population_curves}b. An empirical fit to the numerical data, represented by the dashed black curve, yields the following generalized relationship:
\begin{align}\label{eq:distribution_metabolism}
   \log_{10}\!{ V_c}
    \approx
    \frac{3}{\kappa}(\chi_n-1).
\end{align}
This empirical correlation provides a compact tissue-independent description of the spatial distribution of metabolic activity within the engineered tissue and directly links the degree of metabolic heterogeneity to the balance between cellular oxygen demand and available oxygen supply margin.

\subsection{Operation under localized channel blockage}\label{subsec:step4_blockage}

\begin{figure}
\centering
\begin{tikzpicture}
  \sbox0{\includegraphics[width=1.54in]{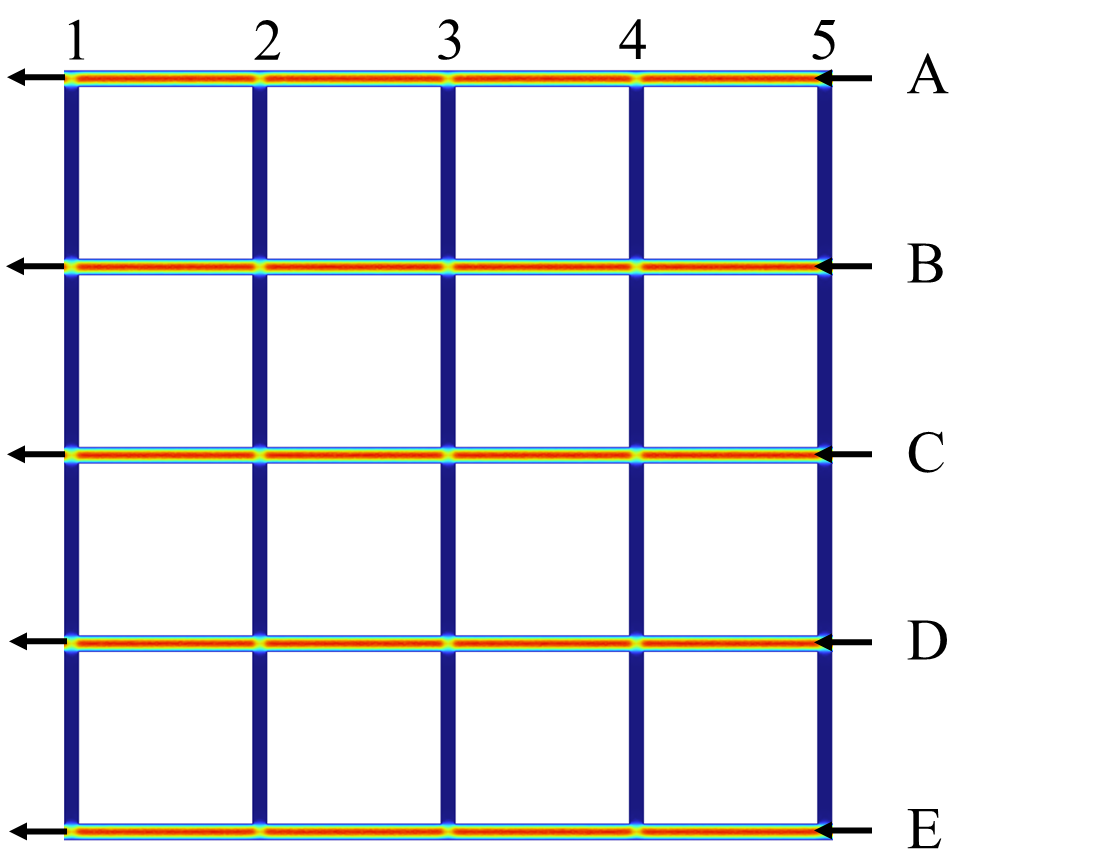} } 
  \node[above right,inner sep=0pt] at (0,0)  {\usebox{0}};
  \node[black] at (0.44\wd0,-0.05\ht0) {(a)};
\end{tikzpicture}
\begin{tikzpicture}
  \sbox0{\includegraphics[width=1.55in]{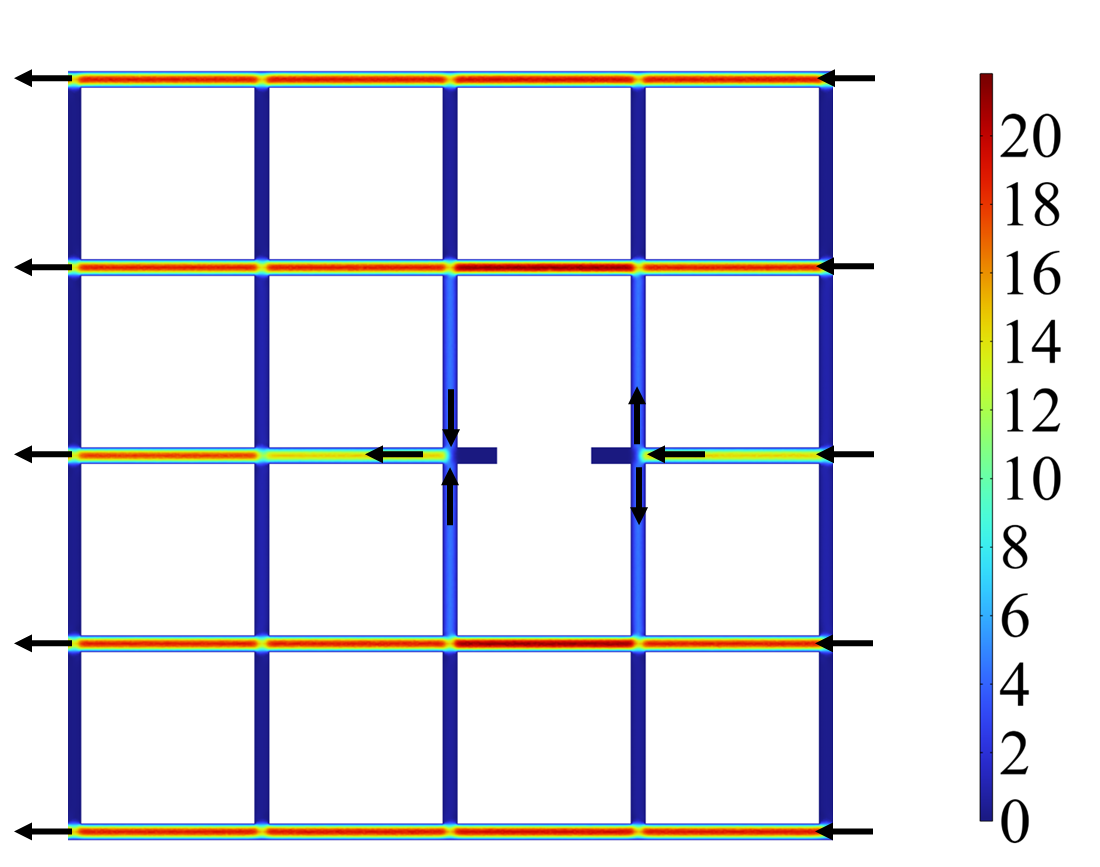} } 
  \node[above right,inner sep=0pt] at (0,0)  {\usebox{0}};
  \node[black] at (0.45\wd0,-0.05\ht0) {(b) \label{fig_5b}};
\end{tikzpicture}
\begin{tikzpicture}
  \sbox0{\includegraphics[width=1.6in]{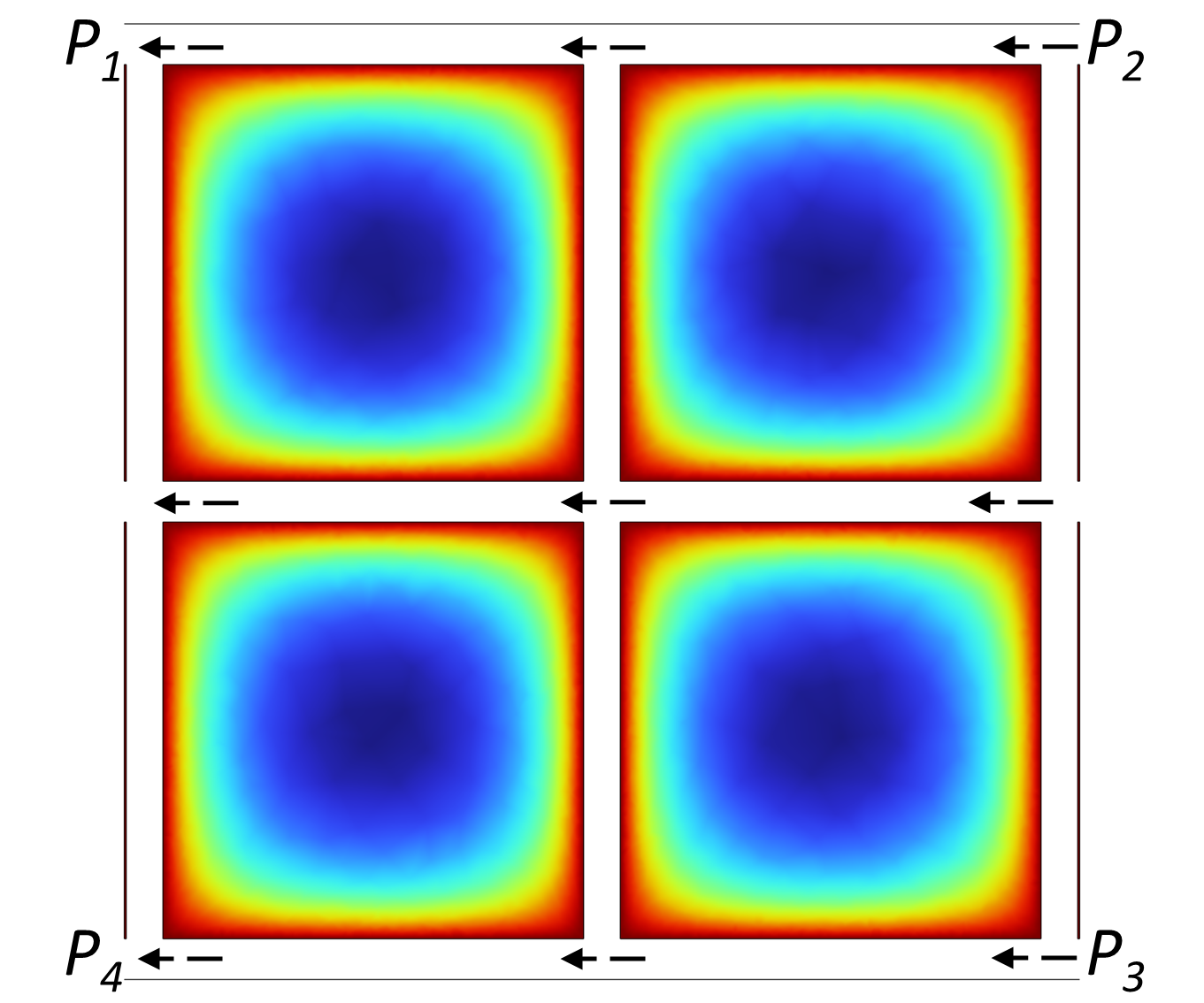} } 
  \node[above right,inner sep=0pt] at (0,0)  {\usebox{0}};
  \node[black] at (0.44\wd0,-0.05\ht0) {(a) design case \label{fig:6A}};
\end{tikzpicture}
\begin{tikzpicture}
  \sbox0{\includegraphics[width=1.6in]{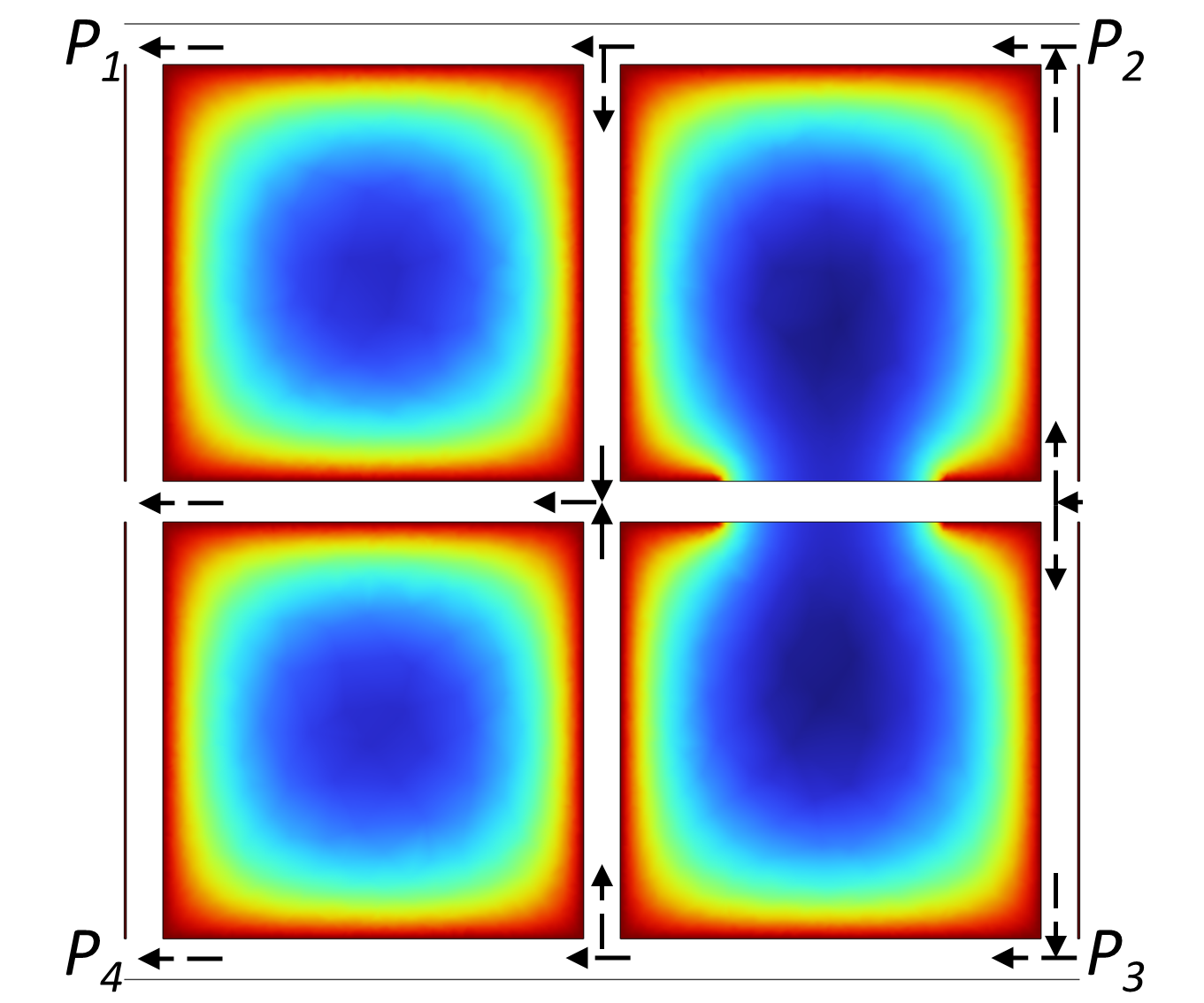} } 
  \node[above right,inner sep=0pt] at (0,0)  {\usebox{0}};
  \node[black] at (0.45\wd0,-0.05\ht0) {(b) clogged channel \label{fig:6B}};
\end{tikzpicture}
\begin{tikzpicture}
  \sbox0{\includegraphics[width=1.6in]{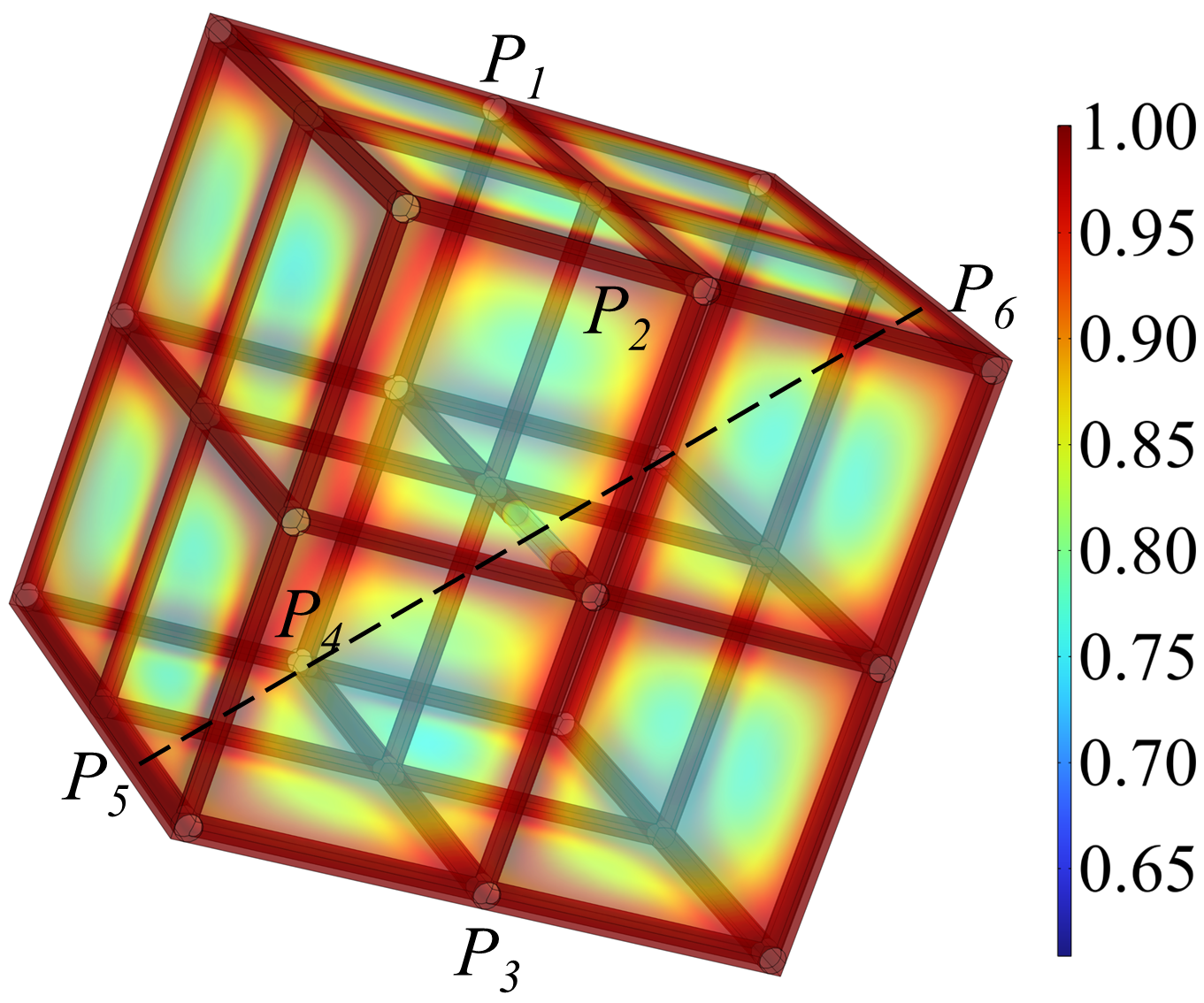} } 
  \node[above right,inner sep=0pt] at (0,0)  {\usebox{0}};
  \node[black] at (0.45\wd0,-0.05\ht0) {(c)  \label{fig:6C}};
\end{tikzpicture}
\begin{tikzpicture}
  \sbox0{\includegraphics[width=1.55in]{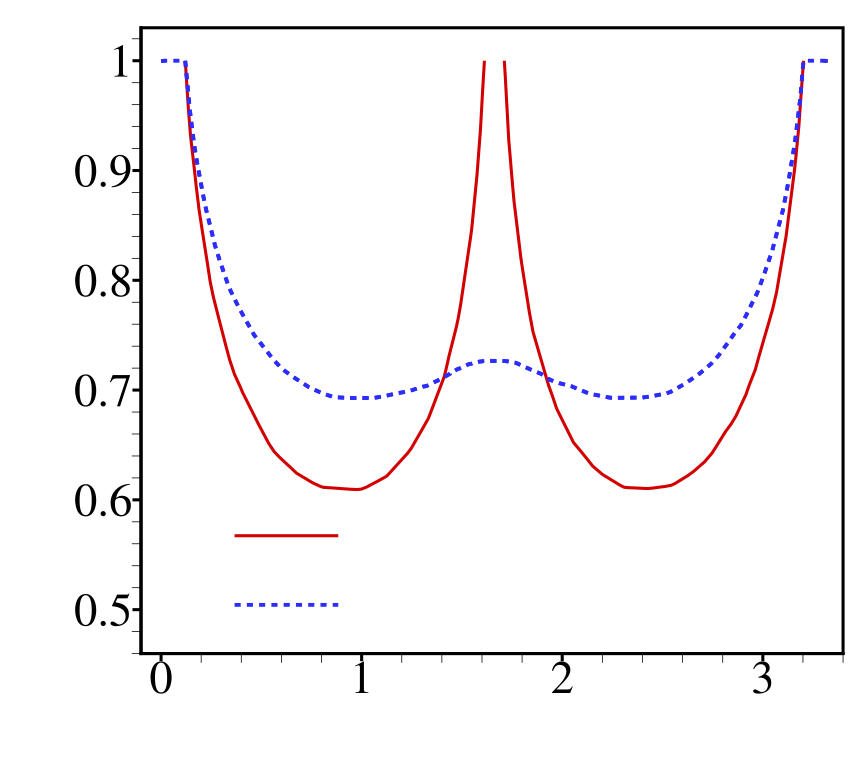} } 
  \node[above right,inner sep=0pt] at (0,0)  {\usebox{0}};
 \node[black] at (0.69\wd0,0.22\ht0) {clogged};
 \node[black] at (0.61\wd0,0.31\ht0) {design };
 \node[black,rotate=90] at (0.01\wd0,0.5\ht0) {$O_2$ conc. (mM)};
  \node[black] at (0.56\wd0,0.04\ht0) {d (on $P_5P_6$) (mm)};
  \node[black] at (0.45\wd0,-0.05\ht0) {(d) \label{fig:6D}};
\end{tikzpicture}
 \caption[Operation under localized channel blockage]{
Operation of the Cartesian grid network under localized channel blockage. 
(a,b) Velocity magnitude within the perfusion network during normal operation and with a blockage of the primary-channel segment 4C, respectively. 
(c--e) Oxygen concentration distribution within the cellular matrix for the nominal and blocked operating conditions in 2D or 3D. 
(f) Oxygen concentration along the diagonal line $(P_5P_6)$ passing through the blocked region. The tissue metabolic parameters are identical to those used in Fig.~\ref{fig:species_unitcell}b. (color online)
}
\label{fig:channel_blockage}
\end{figure}

\subsubsection{Fluid transport within the network}\label{subsubsec:flowinNetwork}
In long-term perfusion systems, localized obstruction of primary channels must not compromise tissue oxygenation or metabolic activity beyond acceptable limits that could induce hypoxia. In the Cartesian grid network illustrated in Fig.~\ref{fig:FunctionalDesignScheme} (right), blockage of a primary-channel segment (for example, due to a trapped gas bubble) creates four alternative flow pathways through the secondary channels connected to the upstream node. Since, following Hagen-Poiseuille equation (Eq. \ref{eq:prdrop_flowate}), the hydraulic resistance of a channel segment scales inversely with the fourth power of its inner radius, the pressure drops across the primary and secondary channel segments scale as $\left(r_p^{(i)}\right)^{-4}$ and $\left(r_{sec}^{(i)}\right)^{-4}$, respectively. 
Assuming, conservatively, that flow redistribution is restricted to the immediate neighboring channels surrounding the blockage, the pressure drop across the blocked segment, $\Delta P_b$, relative to the nominal pressure drop without blockage, $\Delta P$, can be approximated as
\begin{align}
  \Delta P_b
  =
  \Delta P
  \left[
  \frac{2\left(r_p^{(i)}/r_{sec}^{(i)}\right)^4-1}{4}
  +1
  \right]. \label{eq:Blocked_prdrop}
\end{align}
This relationship provides a direct design criterion for sizing the secondary channels and quantifying the operational robustness of the network against potential bubble formation, which depends on the fabrication process and channel surface properties. For example, permitting a $50\%$ increase in pressure drop across a blocked segment, $\Delta P_b = 1.5 (\Delta P)$, for a primary-channel inner radius of $r_p^{(i)}\!=\!50~\mathrm{\mu m}$ yields a corresponding secondary-channel inner radius of $r_{sec}^{(i)} \!\approx \! 45~\mathrm{\mu m}$. Similarly, allowing the pressure drop to double, $\Delta P_b \! = \! 2(\Delta P)$, corresponds to $r_{sec}^{(i)} \!\approx\! 40~\mathrm{\mu m}$.

To analyze this behavior, fluid transport was simulated in a three-dimensional Cartesian grid network containing $4\times4\times4$ cubic tissue units. The network consisted of $5\times5$ primary channels connected by orthogonal secondary channels, while fluid entered and exited exclusively through the primary channels. 
Representative inner radii of $50~\mathrm{\mu m}$ and $45~\mathrm{\mu m}$ were considered for the primary and secondary channels, respectively, with an inter-channel spacing of $1.125~\mathrm{mm}$. A mean inlet velocity of $u_0=10~\mathrm{mm\,s^{-1}}$ was prescribed at the primary-channel inlets, together with an outlet pressure of $P_0=1~\mathrm{bar}$. The culture medium properties were assumed equal to those of water, density $\rho=1000$ kg.m$^{-3}$ and viscosity $\mu=10^{-3}$ Pa.s.
Under normal operating conditions, flow remained confined to the primary channels (with maximum velocity twice of the average, $\approx\!20$ $\mu$m) while the fluid in the secondary channels was essentially stagnant, as shown in Fig.~\ref{fig:channel_blockage}a. 

A localized blockage was then introduced in one primary-channel segment between nodes 3C and 4C, as illustrated in Fig.~\ref{fig:channel_blockage}b. Despite complete obstruction of this segment, perfusion through the affected channel pathway persisted because the secondary channels redirected flow through neighboring primary channels before reconnecting downstream of the blockage. Consequently, elevated flow velocities were observed in the adjacent primary channels, whereas channels farther from the blockage remained only weakly affected. This behavior demonstrates the inherent redundancy and robustness of the Cartesian grid architecture.

\subsubsection{Oxygen supply to the cellular matrix}

To illustrate the influence of localized channel blockage on oxygen transport and tissue metabolic activity, species transport was simulated within the cellular matrix of a tissue construct containing a $2\times2\times2$ Cartesian grid supply network. The outer radii of the primary and secondary channels were taken as $50~\mathrm{\mu m}$ and $40~\mathrm{\mu m}$, respectively. Oxygen concentration was prescribed along the outer channel walls, while the metabolic and diffusional properties of the cellular matrix were chosen consistent with those used in Fig.~\ref{fig:species_unitcell}b.
Two representative operating conditions were considered. In the nominal design case, perfusion occurs only through the primary channels, with oxygen concentrations of $1~\mathrm{mM}$ and $0~\mathrm{mM}$ imposed on the outer surfaces of the primary and secondary channels, respectively. In the perturbed case, a segment of one primary channel is assumed to be obstructed, activating flow redistribution through the secondary channels. Accordingly, an oxygen concentration of $1~\mathrm{mM}$ was imposed on both the primary and secondary channel surfaces, except at the blockage.

Figure~\ref{fig:channel_blockage}c shows the resulting oxygen distribution within the cellular matrix on the midplane $(P_1P_2P_3P_4)$ under nominal operating conditions, whereas Fig.~\ref{fig:channel_blockage}d presents the corresponding distribution following blockage of a primary-channel segment. In the blocked configuration, oxygen concentration decreases locally near the obstructed segment. However, as illustrated in the three-dimensional view in Fig.~\ref{fig:channel_blockage}e, flow activated through the secondary channels partially compensates for the reduced oxygen supply from the blocked primary channel.
The corresponding oxygen concentration profiles along the diagonal line $(P_5P_6)$ passing through the obstructed region are compared in Fig.~\ref{fig:channel_blockage}f. Despite the localized blockage, the minimum oxygen concentration within the tissue segment remains elevated due to compensatory transport through the secondary channels. Overall, these results demonstrate that the Cartesian grid architecture provides substantial robustness against localized channel obstruction by maintaining oxygen delivery and mitigating hypoxic risk within the engineered tissue.

\subsection{Modular designs}

\begin{table*}[!]\centering
\caption[Summary of design results]{Systematic selection of design and process parameters of the Cartesian grid network and tissue model.} \label{tab:DesignResults}
\scriptsize
\begin{tabular}{|c|c|c|c|c|}\toprule
\textbf{Design Parameter}  & \textbf{Tissue model 1} & \textbf{Tissue model 2} & \textbf{Tissue model 3} & \textbf{Remarks and criterion of selection} \\
\hline
$k_M$ [mM], $\overline{R}_{O_{2}}$ [mol/(m$^3$.s)], $c_H$ [mM], $D_{O_2,T}$ [m$^2$.s$^{-1}]$, $\lambda_c$ [$\mu$m]& 0.005, $2.5\times10^{-3}$, 0.01, $7\times10^{-10}$, 37& 0.02, $1\times10^{-3}$, 0.01, $7\times10^{-10}$, 118& 0.01, $4\times10^{-5}$, 0.001, $7\times10^{-10}$, 418& metabolic parameters motivated from table \ref{tab:dataFromLiter}; chosen for demonstration only\\
\hline
Primary channels radius, $r_p^{(i)}$ [$\mu$m]& 50& 50& 50 &  example, fabrication convenience\\
\hline 
Channel walls thickness, $t_w$ [$\mu$m] & 5 & 5 & 5 & example, fabrication convenience\\
\hline
Secondary channels radius, $r_{sec}^{(i)}$ [$\mu$m]& 45 & 45 & 45 & for safety against channel blockage, Eq. \ref{eq:Blocked_prdrop}\\
\hline
Oxygen concentration at network inlet, $c_0$ [mM]& 1 & 1 & 1 & $\widehat{\Delta c}_0 \gtrapprox 50$ for safety against supply fluctuations; below solubility limit\\
\hline
Size of tissue segment (capillary separation), $s$ [mm]& 0.62 & 1.12 & 2.30  & example, using $\hat{\Pi}\!=\!1.5$, $\hat{s}_H$ is estimated from Fig. \ref{fig:species_unitcell}d--f as 16.5, 9.5 and 5.5, respectively.\\
\hline 
Velocity of flow inside a primary channel, $u_0$ [mm.s$^{-1}$] & 10 & 10 & 10 & requirement of low Reynolds number for flow inside the channel, $R\!e=1$\\
\hline 
Outlet reservoir pressure, $P_0$ [bar] & 1.5 & 1.5 & 1.5 & optimize between gas bubble formation and water leakage to hydrogel\\
\hline 
Length of tissue model, $L$ [cm] & 1.5 & 1.1 & 6.7 & example, with $\widehat{Pe}=10$ in Equation \ref{eq:modifPe}.\\
\hline
Number of tissue segments & $24\times24\times24$ & $10\times10\times10$ & $29\times29\times29$ & cubic tissue model with Cartesian network\\
\hline
Total flow rate of culture medium ($\mu$L/s) & 38 & 6.4 & 53.7 & flow between the reservoirs for the above parameters\\
\hline
Glucose concentration at network inlet [mM]& 1.5 & 1.5 & 1.5 & sufficient to not limit the reaction rate. Equation \ref{eq:Stoichio_metabolism}\\
\hline 
Oxygen cellular demand--vascular supply ratio ($\gamma$) & 32 & 34 & 40 & Eq. \ref{eq:demand-supplyRatio}, \ref{eq:cartes_supplyLength}; Similar to the \textit{in vivo} values in table \ref{tab:dataFromLiter}\\
\hline
\end{tabular}
\end{table*}

Representative modular tissue designs corresponding to the three major classes of human tissues are summarized in Table~\ref{tab:DesignResults} along with the systematic parameter selection or estimation logic. These designs are derived using the transport constraints, hypoxic sizing criteria, and empirical scaling relationships established in the preceding sections for the Cartesian grid supply-network architecture.
The hypoxic sizing maps presented in Figs.~\ref{fig:species_unitcell}d--f provide the allowable range of tissue-unit size, $s\!<\!s_H$, through the critical oxygen demand--supply ratio $\gamma_H$ for different combinations of geometric and operational parameters. For a given tissue type, the characteristic cubic tissue-unit size $s$ must therefore be selected below this hypoxic limit to ensure sustained oxygenation throughout the cellular matrix.
The analysis further indicates that the hypoxic size is highly sensitive to the normalized oxygen supply concentration in the regime $\hat{c}_0\sim1$. Consequently, stable operation is favored under conditions where $\hat{c}_0 \! \gg \! 1$, while remaining below the oxygen solubility limit to minimize bubble formation within the perfusion network. Operating within this regime also improves robustness against fluctuations in inlet oxygen concentration and localized transport disturbances.

The maximum practical network length, $L$, is constrained by the requirement of maintaining sufficiently large modified Péclet numbers to preserve nearly uniform oxygen concentration along the channel walls, as described by Eq.~\ref{eq:modifPe}. This condition ensures that axial transport within the channels remains dominant over radial oxygen loss into the surrounding tissue.
In contrast to oxygen, glucose solubility in aqueous culture media is substantially higher and therefore typically does not impose a primary transport limitation. Nevertheless, the inlet glucose concentration may be maintained approximately proportional to the oxygen supply concentration according to the stoichiometric metabolic relationship in Eq.~\ref{eq:Stoichio_metabolism}, thereby ensuring balanced substrate availability throughout the engineered tissue construct.

\section{Discussion}

Optimization of the network design involves nuanced trade-offs arising from the strong coupling between geometric, material, and operational parameters, together with both transport-related and practical fabrication constraints. By incorporating conservative design margins, including assumptions of a fully matured cellular matrix, neglecting secondary-channel contributions during primary-channel sizing, and sizing the secondary channels to confine flow redistribution during blockage, the proposed modular designs exhibit robustness against uncertainties, spatial nonuniformities, and temporal variations in intrinsic cellular metabolic parameters, including the Michaelis--Menten constants.
The present results demonstrate that oxygen delivery and metabolic uniformity are governed by the coupled effects of tissue metabolic demand (), channel geometry, and wall permeability ($\hat{\Pi}_{O_{2}}$).  Within this framework, the critical demand--supply ratio $\gamma_H$, or equivalently the hypoxic size $s_H$, provides a compact tissue-independent metric for evaluating the maximum hypoxia-free tissue dimensions achievable for a given network configuration, while the metabolic distribution is quantified in terms of the parameter $\kappa$ in Eq. \ref{eq:distribution_metabolism}.

A key operational requirement is maintaining sufficiently large modified Péclet numbers, $\widehat{Pe}\gg1$, to preserve nearly uniform oxygen concentration along the channel length and avoid axial oxygen depletion. However, excessively large flow velocities increase pressure gradients across the channel walls, potentially promoting solvent leakage into the surrounding hydrogel matrix. Thus, channel flow conditions must balance transport uniformity with hydraulic stability.
Secondary-channel sizing introduces another trade-off, between robustness and compactness. Larger radius secondary channels improve flow redistribution during localized blockage and thereby enhance operational reliability, but may reduce available tissue volume and constrain cellular packing density and inter-cellular connections. Nevertheless, the present analysis demonstrates that the Cartesian grid architecture can effectively sustain oxygen delivery under localized channel obstruction.

The ultimate size limitation of the proposed architecture arises from its non-hierarchical supply network structure. As channel length (between the two external fluid reservoirs) increases, the unwanted axial concentration gradients become significant and may eventually induce downstream hypoxia. Consequently, the maximum achievable tissue size is primarily constrained along the flow direction, while the aspect ratio of the tissue model could influence the tissue-dependent biological modeling accuracy.

The Cartesian grid network analyzed in this study serves as a representative minimal architecture for developing a generalized transport-based framework for engineered tissue design. The resulting modular designs achieved oxygen demand--supply ratios of $\gamma \! \sim \! 30$--$40$, comparable to representative \textit{in vivo} tissues despite the non-hierarchical network architecture. In particular, the proposed dimensionless parameters and correlations governing hypoxic sizing (Figs.~\ref{fig:species_unitcell}d--f) and metabolic activity distribution (Fig.~\ref{fig:metaboliv_population_curves}) provide tissue-independent metrics for comparing diverse supply-network morphologies and guiding the design of constructs with more physiologically relevant metabolic behavior.

At present, however, direct experimental measurements of spatial species transport and metabolic activity in both \textit{in vivo} tissues and vascularized \textit{in vitro} tissue models remain limited. Consequently, the present framework should be viewed as a forward-looking foundation for integrating future experimental data into transport-guided tissue design. As such datasets become available, the proposed design parameters and operational conditions can be refined to better reproduce \textit{in vivo}-like metabolic distributions while retaining the simplicity and manufacturability of the Cartesian grid-like architecture.

Analogous to natural vascular systems, the modular tissue designs proposed in Table~\ref{tab:DesignResults} employ similar channel geometries and operating conditions across different tissue models, while varying the channels spacing to accommodate tissue-specific metabolic demands. This strategy enables standardized fabrication and perfusion operation setup independent of the target tissue type. 
Furthermore, the proposed minimal Cartesian architecture is compatible with scalable, cheaper and accessible biofabrication approaches, including casting and sacrificial-template methods, in addition to advanced light-based additive manufacturing techniques such as SLA and DLP printing.

\section{Conclusions}
Tissue models with fabricated supply networks are governed by fluid and channel material properties that differ fundamentally from those of native vasculature, resulting in distinct flow and species transport characteristics. Consequently, their design requires a bioengineering approach that extends beyond merely replicating \textit{in vivo} vascular structures.  
This study presented a transport-governed analytical framework for the design of scalable three-dimensional engineered tissues capable of sustaining \textit{in vivo}-like metabolic functionality while remaining compatible with simple fabrication and reliable long-term operation. A tissue-independent nondimensional formulation coupling tissue metabolism, species transport phenomena, and perfusion-network engineering was developed and validated against available organoid-scale experimental and computational data \citep{grimes2014method,magliaro2019allometric}, due to the lack of directly relevant large tissue-scale species/metabolic distribution data. 
Using a minimal Cartesian-grid architecture as a representative platform, scaling laws governing hypoxic limits (Fig. \ref{fig:species_unitcell}d--f) and spatial metabolic activity distributions (Fig. \ref{fig:metaboliv_population_curves}) were identified as functions of both vascular structural sufficiency ($\gamma$) and supply concentration adequacy ($\kappa$). These relationships enabled the derivation of modular tissue designs spanning the broad metabolic spectrum of human tissues (Table \ref{tab:DesignResults}), while maintaining physiologically relevant oxygen demand--vascular supply ratios ($\gamma$) comparable to those observed in native tissues. The analysis further demonstrated the inherent fluidic and metabolic robustness of the proposed architecture against localized channel blockage through flow redistribution via secondary channels. 
Beyond the specific geometry considered here, the proposed dimensionless framework, identified characteristic parameters, and derived scaling correlations establish a generalized foundation for the quantitative comparison and optimization of diverse vascularized tissue architectures. Collectively, this work provides a rigorous bioengineering foundation for realizing centimeter-scale \textit{in vitro} tissue systems with physiologically relevant metabolic behavior.

\begin{appendices}
\section{Integration of species transport inside the channel}\label{append:integral}

The variable separable form $\tilde{c}_{i,ch}$ can be expressed as, 
\begin{align}\label{eq:c_ansatz}
    \tilde{c}_{i,ch} = I(\tilde{r}) \, J(\tilde{z})
\end{align}
For a fully developed channel flow where $\tilde{u}_r = 0 $, the mass conservation equation from equation \ref{eq:NS_momentum,mass} leads to an axial velocity, $\tilde{u}_z(\tilde{r}) $, that depends solely on the radial coordinate at steady state. Therefore, by applying the integral $\int_0^1 2 \pi \tilde{r} d\tilde{r} \int_0^1 d\tilde{z}$ to equation \ref{eq:Nondim_species_inside_channel}, the following expression is obtained.
\begin{align} \nonumber
    &\int_0^1 \tilde{r}\, d \tilde{r} \, I(\tilde{r}) \int_0^1 d\tilde{z} \pdv[2]{J(\tilde{z})}{\tilde{z}}  \\ \nonumber
   & + \left( \frac{L}{r_p^{(i)}} \right)^2 \int_0^1 d\tilde{r} \pdv{\tilde{r} \pdv{I(\tilde{r})}{\tilde{r}} }{\tilde{r}} \int_0^1 d\tilde{z} \, J(\tilde{z}) \\ 
 &   + Pe \left( \frac{D_{O_2,ch}}{D_{i,ch}} \right) \int_0^1 \tilde{r}\, d\tilde{r} \, \tilde{u}_z(\tilde{r}) \, I(\tilde{r}) \int_0^1 d\tilde{z} \pdv{J(\tilde{z})}{\tilde{z}} =0
\end{align}
\begin{align}\nonumber
    \implies  &\int_0^1 \tilde{r}\, d \tilde{r} \, I(\tilde{r}) \left[ \pdv{J(\tilde{z})}{\tilde{z}} \right]_{\tilde{z}=0}^{\tilde{z}=1}  \\ \nonumber
    & + \left( \frac{L}{r_p^{(i)}} \right)^2 \int_0^1 d\tilde{z} \, J(\tilde{z}) \left[\tilde{r} \pdv{I(\tilde{r})}{\tilde{r}}\right]_{\tilde{r}=0}^{\tilde{r}=1}  \\ 
    & + Pe \left( \frac{D_{O_2,ch}}{D_{i,ch}} \right) \int_0^1 \tilde{r}\, d\tilde{r} \, \tilde{u}_z(\tilde{r}) \, I(\tilde{r}) \left[J(\tilde{z})\right]_{\tilde{z}=0}^{\tilde{z}=1} =0
\end{align}
Due to the radial symmetry of the system, $\pdv{I(\tilde{r})}{\tilde{r}}=0$ at $\tilde{r}=0$. As a result, the expression can be rewritten in terms of $\tilde{c}_{i,ch}$ using equation \ref{eq:c_ansatz}, leading to the form given in equation \ref{eq:integral_eq_1_refined}.

\section{Numerical method validation}\label{append:validation}

The numerical framework for coupled species transport and metabolic reaction modeling was validated against established experimental and theoretical studies reported in the literature.

\subsection{Tumor organoids reported by \citet{grimes2014method}}
\begin{figure*}
\centering
\begin{tikzpicture}
  \sbox0{\includegraphics[width=2.3in]{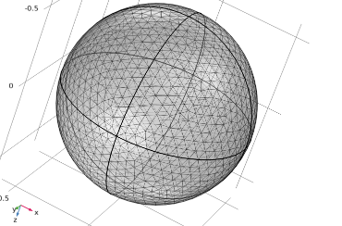} } 
  \node[above right,inner sep=0pt] at (0,0)  {\usebox{0}};
  \node[black,rotate=90] at (0.01\wd0,0.58\ht0) {mm};
  \node[black] at (0.02\wd0,0.95\ht0) {(a)};
  \label{fig:9a}
\end{tikzpicture}
\begin{tikzpicture}
  \sbox0{\includegraphics[width=2.2in]{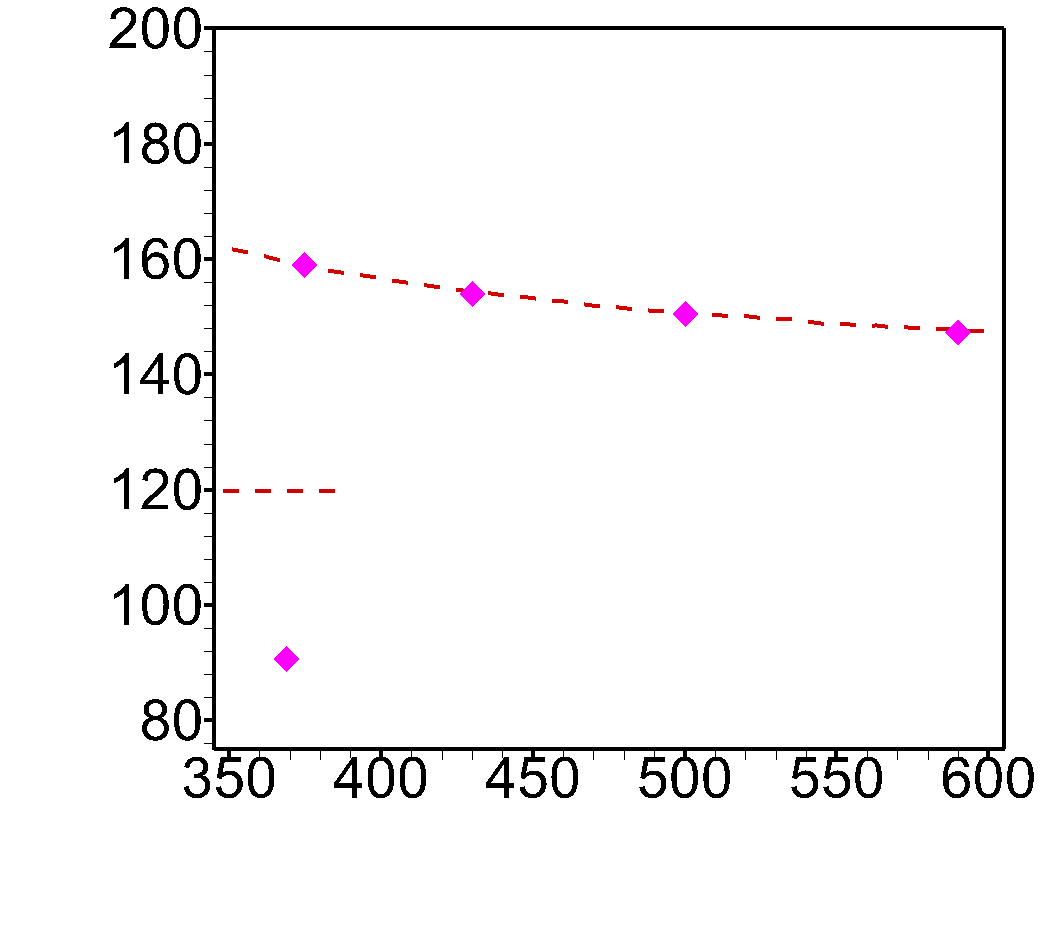}  } 
  \node[above right,inner sep=0pt] at (0,0) {\usebox{0}};
  \node[black] at (0.6\wd0,0.01\ht0) {$r_o$ [$\mu$m]};
  \node[black,rotate=90] at (0.01\wd0,0.58\ht0) {$r_c$ [$\mu$m]};
  \node[black] at (0.02\wd0,0.95\ht0) {(b) };
  \node[white,rotate=0] at (0.58\wd0,0.56\ht0) {Hypoxic region};
  \node[black,rotate=0] at (0.6\wd0,0.475\ht0) {Grimes \textit{et.al.}\citep{grimes2014method}};
  \node[black,rotate=0] at (0.5\wd0,0.3\ht0) {This study};
  \label{fig:9b}
\end{tikzpicture}
\begin{tikzpicture}
  \sbox0{\includegraphics[width=2.2in]{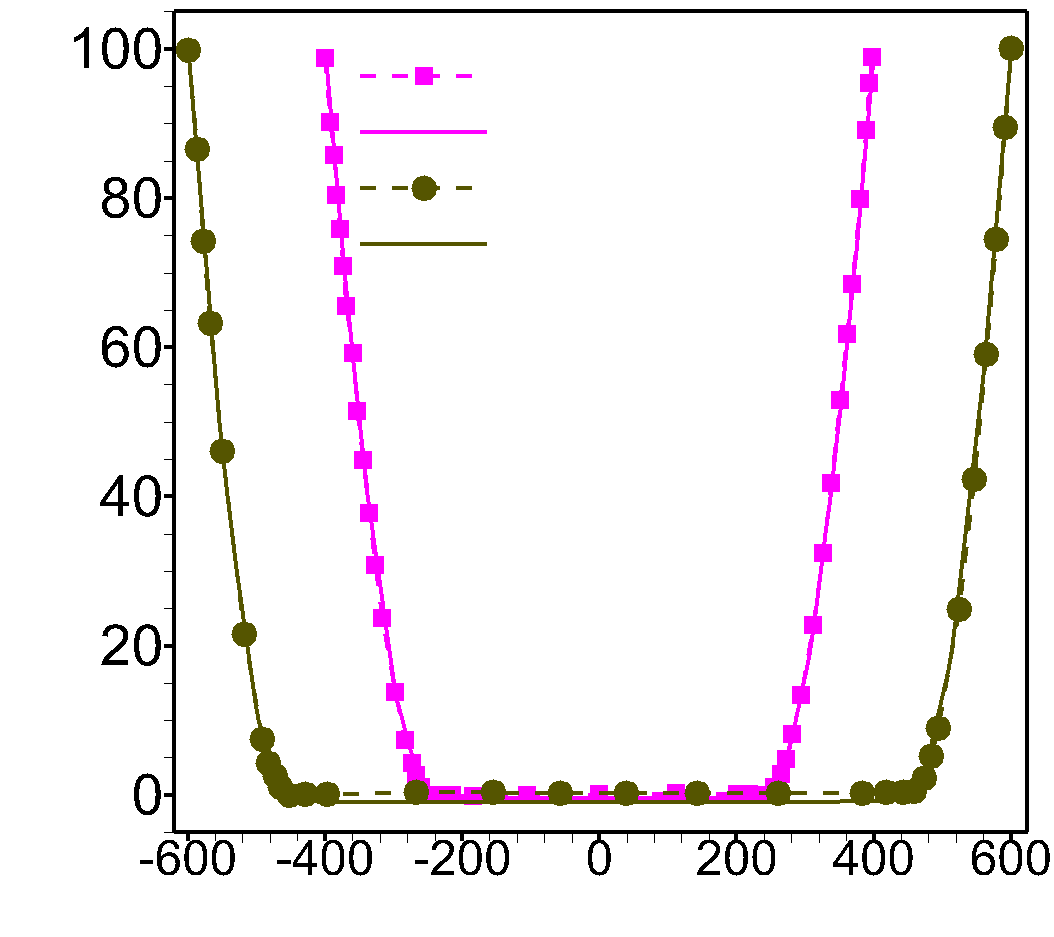}  } 
  \node[above right,inner sep=0pt] at (0,0) {\usebox{0}};
  \node[black] at (0.6\wd0,0.01\ht0) {radial coordinate [$\mu$m]};
  \node[black,rotate=90] at (0.01\wd0,0.53\ht0) {p$_{O_2}$ [mmHg]};
  \node[black] at (0.02\wd0,0.95\ht0) {(c) };
  \node[black,rotate=0] at (0.63\wd0,0.94\ht0) {$r_o=400 \mu$m \citep{grimes2014method} };
  \node[black,rotate=0] at (0.6\wd0,0.87\ht0) {$r_o=400 \mu$m};
  \node[black,rotate=0] at (0.63\wd0,0.8\ht0) {$r_o=600 \mu$m \citep{grimes2014method}};
  \node[black,rotate=0] at (0.6\wd0,0.73\ht0) {$r_o=600 \mu$m };
  \label{fig:9c}
\end{tikzpicture}
\begin{tikzpicture}
  \sbox0{\includegraphics[width=2.2in]{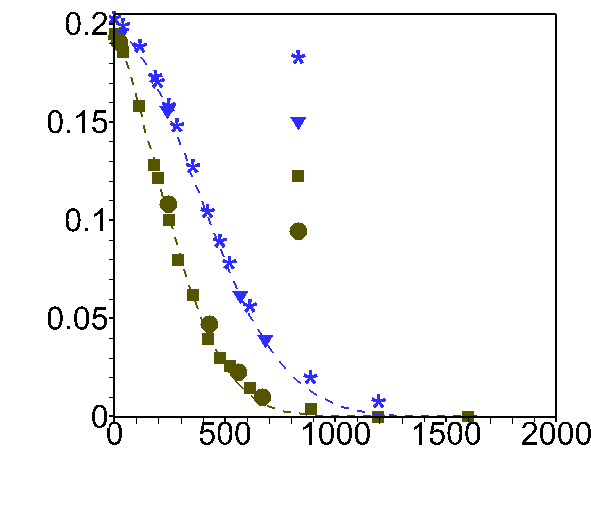}  } 
  \node[above right,inner sep=0pt] at (0,0) {\usebox{0}};
  \node[black] at (0.6\wd0,0.01\ht0) {organoid radius [$\mu$m]};
  \node[black,rotate=90] at (0.01\wd0,0.58\ht0) {c$_{O_2,min}$ [mol/m$^3$]};
  \node[black] at (0.02\wd0,0.95\ht0) {(d) };
  \node[black,rotate=0] at (0.72\wd0,0.89\ht0) {no hydrogel \citep{magliaro2019allometric} };
  \node[black,rotate=0] at (0.67\wd0,0.77\ht0) {no hydrogel};
  \node[black,rotate=0] at (0.73\wd0,0.67\ht0) {with hydrogel \citep{magliaro2019allometric}};
  \node[black,rotate=0] at (0.7\wd0,0.56\ht0) {with hydrogel};
  \label{fig:9d}
\end{tikzpicture}
 \caption[ Validation with \citet{grimes2014method}]{(a) Numerical setup showing the computational domain discretized into elementary tetrahedral finite elements. (b) Variation of the critical oxygen penetration radius, $r_c$, with organoid radius, $r_o$, compared with the experimental observations of \citet{grimes2014method} for empirical parameter $r_l = 233~\mu\text{m}$. (c) Radial oxygen partial pressure distributions inside spherical organoids of different radii, compared with the analytical estimations reported by \citet{grimes2014method}. (d) Benchmarking for brain tissues based on \citet{magliaro2019allometric}. (color online)
 }
 \label{fig:append_validation}
\end{figure*}
Experimental measurements of spatial oxygen distributions within engineered tissues containing complex three-dimensional supply networks remain limited. However, several studies have reported hypoxic penetration depths and viable-region sizes in cellular spheroids and organoids, providing suitable benchmarks for validating diffusion--reaction transport models. In particular, \citet{grimes2014method} experimentally quantified oxygen penetration depths in multicellular tumor spheroids using positron emission tomography imaging. Owing to the distinct metabolic characteristics of tumor cells, including enhanced tolerance to acidic microenvironments, oxygen consumption was approximated using a constant uptake rate whenever the local oxygen concentration remained nonzero. Consequently, unlike Michaelis--Menten kinetics, the metabolic consumption rate was assumed to be weakly dependent on the local oxygen concentration.

Based on these assumptions, \citet{grimes2014method} proposed a simplified diffusion--consumption model for oxygen transport within a spherical organoid and estimated the uniform oxygen consumption rate by fitting the experimentally measured hypoxic penetration depth. The resulting model was subsequently used to predict the spatial oxygen distribution within the spheroid.
For validation of the present numerical framework, the oxygen transport and consumption parameters reported by \citet{grimes2014method} for multicellular tumor spheroids were adopted, as reformulated and summarized in the Supplementary Information. The corresponding three-dimensional computational geometry used to solve the oxygen diffusion--reaction equations is shown in Fig.~\ref{fig:append_validation}a.

The predicted critical oxygen penetration depths and corresponding radial oxygen concentration profiles show excellent agreement with the experimental observations and analytical estimates reported by \citet{grimes2014method}, as illustrated in Figs.~\ref{fig:append_validation}b and \ref{fig:append_validation}c, respectively. The results capture the strong dependence of oxygen penetration and intra-tissue oxygen distribution on organoid size. More importantly, the numerical model accurately reproduces the experimentally observed onset and spatial extent of hypoxic regions within the organoid core as the characteristic tissue length scale increases.

\subsection{Organoid modeling by \citet{magliaro2019allometric}}

\citet{magliaro2019allometric} investigated oxygen transport and metabolic scaling in human brain organoids using a reaction--diffusion framework coupled with Michaelis--Menten oxygen consumption kinetics. Their model employed a Michaelis--Menten constant of $k_M = 0.201~\mathrm{mM}$ together with a slow cellular proliferation (relative to species transport) model to represent the long-term growth dynamics of the midbrain organoids experimentally reported by \citet{berger2018millifluidic}. Three organoid configurations were analyzed: (i) a spherical cellular organoid without an extracellular matrix, (ii) a spherical organoid encapsulated within a hydrogel (Matrigel) matrix, and (iii) a hydrogel-embedded organoid containing an internal perfusable supply channel. The corresponding geometrical, transport, and metabolic parameters were adopted from Table~3 and the associated descriptions in their study.

The results reproduced in Fig.~\ref{fig:append_validation}d illustrate the variation of the minimum oxygen concentration within the cellular domain as a function of organoid size and configuration. Predictions obtained using the present numerical framework show excellent agreement with the computational estimates reported by \citet{magliaro2019allometric}, thereby further validating the proposed transport--metabolism modeling methodology for engineered tissue systems incorporating extracellular matrices.

\end{appendices}


\section*{Conflict of interest}
The author declares no conflicts of interest related to this work.

\section*{Supporting information}
\textit{Supplementary Information} document is provided with this manuscript.

\section*{Data availability}
Simulation codes may be available from the author upon reasonable request. All other data are included within the manuscript.

\bibliography{apssamp}

\end{document}